\documentclass[11pt]{article}

\usepackage[letterpaper,margin=1in]{geometry}
\usepackage[utf8]{inputenc}
\usepackage[T1]{fontenc}
\usepackage{dsfont}
\usepackage[expansion=false,patch=none]{microtype}  
\usepackage[hidelinks]{hyperref}
\usepackage{url}
\usepackage{bookmark}      
\usepackage{booktabs}
\usepackage{amsfonts}
\usepackage{amsmath}
\usepackage{amssymb}
\usepackage{nicefrac}
\usepackage{xcolor}
\usepackage{graphicx}
\usepackage{algorithm}
\usepackage{algpseudocode}
\usepackage{multirow}
\usepackage{subcaption}
\usepackage[most]{tcolorbox}
\usepackage{titlesec}
\usepackage[font=small,labelfont=bf]{caption}
\usepackage{setspace}
\usepackage{bm}
\usepackage[labelfont=bf,labelsep=period,figurename=Fig.]{caption}
\usepackage[super,sort&compress]{natbib}
\bibpunct{}{}{,}{s}{}{}
\DeclareUnicodeCharacter{2212}{-}
\DeclareUnicodeCharacter{2013}{--}

\titleformat{\section}{\large\bfseries}{}{0pt}{}
\titleformat{\subsection}{\normalsize\bfseries}{}{0pt}{}
\titleformat{\subsubsection}{\normalsize\itshape}{}{0pt}{}
\titlespacing*{\section}{0pt}{1.6em}{0.5em}
\titlespacing*{\subsection}{0pt}{1.2em}{0.35em}

\definecolor{titleboxbg}{HTML}{F0EEF8}

\begin{document}

\begin{tcolorbox}[
  enhanced,
  colback=titleboxbg,
  colframe=titleboxbg,
  arc=10pt,
  boxrule=0pt,
  left=14pt, right=14pt, top=12pt, bottom=12pt,
  before skip=0pt, after skip=18pt,
  breakable,
]

{\raggedright\LARGE\bfseries A conditional flow matching model for heterogeneous catalyst design\par}

\vspace{1em}

{\raggedright\bfseries
Dean M. Sweeney\textsuperscript{1},
Weichi Yao\textsuperscript{2},
Varun Madhavan\textsuperscript{1},
Yixin Wang\textsuperscript{2},
Bryan R. Goldsmith\textsuperscript{1,*}\par}

\vspace{0.4em}

{\raggedright
\textsuperscript{1}Department of Chemical Engineering, University of Michigan, Ann Arbor\par
\textsuperscript{2}Department of Statistics, University of Michigan, Ann Arbor\par}

\vspace{1.2em}
Designing heterogeneous catalysts requires identifying stable materials with targeted adsorbate--surface interactions. Yet, the vast chemical design space is difficult to navigate with traditional experimental and computational approaches. We present GACE (Generative Adsorbate--Catalyst Engineer), a conditional flow matching model that generates adsorbate--catalyst structures with target binding energies. Trained on 460,000 adsorbate--catalyst pairs, GACE uses a transformer with adsorbate--catalyst cross-attention to achieve rapid generation with state-of-the-art validity, uniqueness, and novelty. Within a discovery pipeline that ensures valid, unique, and relaxed structures, GACE proposes 109 metastable and theoretically active palladium and platinum alloys for the hydrogen evolution reaction. These include known catalysts, such as platinum, and less-studied trimetallic alloys with reduced precious metal loading. For electrocatalytic nitrate reduction, an inpainting algorithm steers generation toward relevant elements, and GACE proposes 362 metastable and active candidates. This work extends generative modeling from a materials generator to a targeted inverse design pipeline, applicable to domain scientists.
\vspace{1em}

\noindent\textbf{*Correspondence:} Bryan R. Goldsmith: \texttt{bgoldsm@umich.edu}\\
\textbf{Code:} \url{https://github.com/DeanMSweeney/gace}\\
\textbf{Keywords:} Heterogeneous Catalysis, Flow Matching, Conditional Generation

\end{tcolorbox}

\clearpage
\section{Introduction}
\label{sec:intro}

Heterogeneous catalysis is involved in 70--90\% of industrial catalytic processes, including petroleum refining, emissions control, chemical production, and pharmaceutical manufacturing \cite{noauthor_catalyst_nodate}. Decades of research have established the central role of adsorbate--surface interactions in governing catalytic activity and selectivity \cite{noauthor_fundamental_2014}. These developments have enabled descriptor-based approaches to rational catalyst design. One particular strategy is to relate the adsorption energies of key reaction intermediates to catalytic activity via adsorbate scaling and Brønsted--Evans--Polanyi relations \cite{gao_breaking_2022, noauthor_fundamental_2014}. For many reactions, these relations give rise to narrow ranges of adsorbate binding energies associated with high catalytic performance \cite{mao_computational_2021}. However, efficiently identifying catalyst structures with desired adsorbate binding energies and thus performance remains a central challenge for catalyst discovery. 

High-throughput computational screening has emerged as an important approach to catalyst discovery \cite{jiang_predictive_2025, musa_accelerating_2022, casillo_catalysis_2025}, aided by increasingly large materials databases \cite{tran_open_2023, chanussot_open_2021, noauthor_250917862_nodate}. Through forward screening, these methods evaluate candidate materials against criteria such as stability under reaction conditions, cost, activity, and selectivity \cite{tran_screening_2022, tran_active_2018, oguz_machine_2025}. Typically, candidate surfaces are then evaluated for their chemical activity by placing adsorbates on them and calculating their binding energies to determine whether they fall within the high-activity regions identified by the known scaling relations \cite{lan_adsorbml_2023}. This downselection process can be highly inefficient, as many candidates fall outside the desired region. Altogether, conventional screening remains constrained by the candidate space enumerated \textit{a priori} and cannot directly generate structures optimized toward a desired catalytic property.

Recent advances in generative artificial intelligence (AI) have enabled the direct generation of novel molecules and materials \cite{de_breuck_generative_2025, park_has_2024, xu_evolution_2026}, moving beyond conventional approaches that screen pre-existing candidate libraries. Among these approaches, diffusion-based and autoregressive models have emerged as prominent generative frameworks for molecular and materials design. These methods learn models \(p_\theta(\bm{x})\) that approximate the distribution of molecular or material structures represented in the training data, and generate candidate structures by sampling from the learned distribution, \(\bm{x} \sim p_\theta(\bm{x})\). Such models have shown state-of-the-art performance in unconditional bulk crystal generation \cite{miller_flowmm_2024, zeni_generative_2025, pakornchote_diffusion_2024, sriram_flowllm_2024, antunes_crystal_2024} and molecule generation \cite{watson_novo_2023, dunn_mixed_2024, vonessen_tabasco_2025, irwin_semlaflow_2025}, with recent models, such as ZATOM-1 and ADiT \cite{morehead_zatom-1_2026, joshi_all-atom_2025}, enabling joint generation of materials and molecules. Increasingly, generative models are being developed for property-conditioned generation, in which the model learns the underlying conditional probability distribution, $p(\bm{x}\mid\bm{y})$, to generate molecules and materials with target properties $\bm{y}$ \cite{zeng_propmolflow_2026, luo_crystalflow_2025, huang_novo_2026, park_guiding_2026, cretu_zatom-2_2026}. 

An open challenge is generating adsorbate--catalyst structures conditioned on target binding energies across diverse adsorbates. Unlike molecules and bulk crystals, an adsorbate--catalyst structure consists of a periodic surface and a bound molecule (adsorbate) whose configuration depends on the local surface environment. Generating these structures therefore requires simultaneously constructing a physically valid catalyst surface and a chemically plausible adsorption configuration. As such, existing generative models for heterogeneous catalysis have largely been restricted to adsorbate placement or transition state searches on predefined surfaces \cite{kolluru_adsorbdiff_2024, qiu_adsorbflow_2026, pakornchote_catwalk_2026}, catalyst generation for a specific reaction \cite{ishikawa_heterogeneous_2022, podina_catalyst_2025, yang_diffusion_2025, kim_llamalysis_nodate}, or compositional changes to a predefined structure \cite{chen_compgen_2025}. Models have also been developed for unconditional generation of adsorbate--catalyst configurations \cite{mok_generative_2024, kim_catflow_2026}. However, such methods lack property-conditioned generation and thus suffer from the same forward-screening limitations as conventional approaches. Recently, concurrent work has begun to develop conditional generative models for heterogeneous catalysis \cite{doo_catalyst_2026, mok_toward_2026}, although challenges remain in training and sampling efficiency, stability assessment of the generated materials, and generation with the target adsorbate. Therefore, to increase the utility of inverse design to domain scientists, there remains a need for new methods that (1) efficiently generate realistic adsorbate--catalyst structures with target properties and (2) integrate directly with stability assessments.

To address these limitations, we present GACE (Generative Adsorbate--Catalyst Engineer), a flow-matching model that iteratively transforms Gaussian noise into an adsorbate--catalyst configuration conditioned on a target binding energy and adsorbate composition. GACE employs a deliberately simplified non-equivariant transformer (170~M parameters) initialized from the pretrained weights of ZATOM-1 \cite{morehead_zatom-1_2026}, enabling fast training for future fine-tuning (142 GH200 GPU-hours) and rapid generation for rigorous post-generation screening (0.10 s per structure). In contrast, existing generative models for catalysis exceed 400~M parameters \cite{kim_catflow_2026}, can require over 1200 GH200 GPU-hours of training \cite{doo_catalyst_2026}, and sample roughly 2 to 50 times more slowly \cite{doo_catalyst_2026, mok_toward_2026}. We demonstrate that competitive performance can be achieved at a fraction of this cost by letting an expressive transformer learn physical symmetries from the data through representation and augmentation rather than imposing them. Altogether, GACE generates physically realistic adsorbate--catalyst structures with state-of-the-art validity, uniqueness, and novelty. Rather than using GACE solely as a materials generator, we integrate it into an inverse design pipeline that (1) generates adsorbate--catalyst configurations conditioned on the adsorbate identity and target binding energy, (2) filters out invalid or duplicated structures, (3) validates the binding energy of the generated samples with a machine-learned interatomic potential (MLIP), and (4) assesses their metastability through the energy above the convex hull and the surface energy. Using only the hydrogen binding energy as a descriptor, this pipeline rediscovered high-performing catalysts for the hydrogen evolution reaction, including Pt and Pt$_3$V, as well as less-studied candidates that reduce precious metal loading. Finally, we used an inpainting algorithm to bias GACE toward materials relevant for electrocatalytic nitrate reduction (ENR) and to navigate its multi-descriptor design space to propose 362 catalysts that are theoretically active at three applied potentials. These include Rh$_3$Pt and Ni$_2$PtFe, which to our knowledge have not been explored for ENR. Altogether, this work demonstrates how generative AI can accelerate the inverse design of heterogeneous catalysts.

\section{Results}
\label{sec:results}

\subsection{Overview}
\label{sec:results-workflow}

\begin{figure}[!t]
    \centering
    \includegraphics[width=1.00\linewidth]{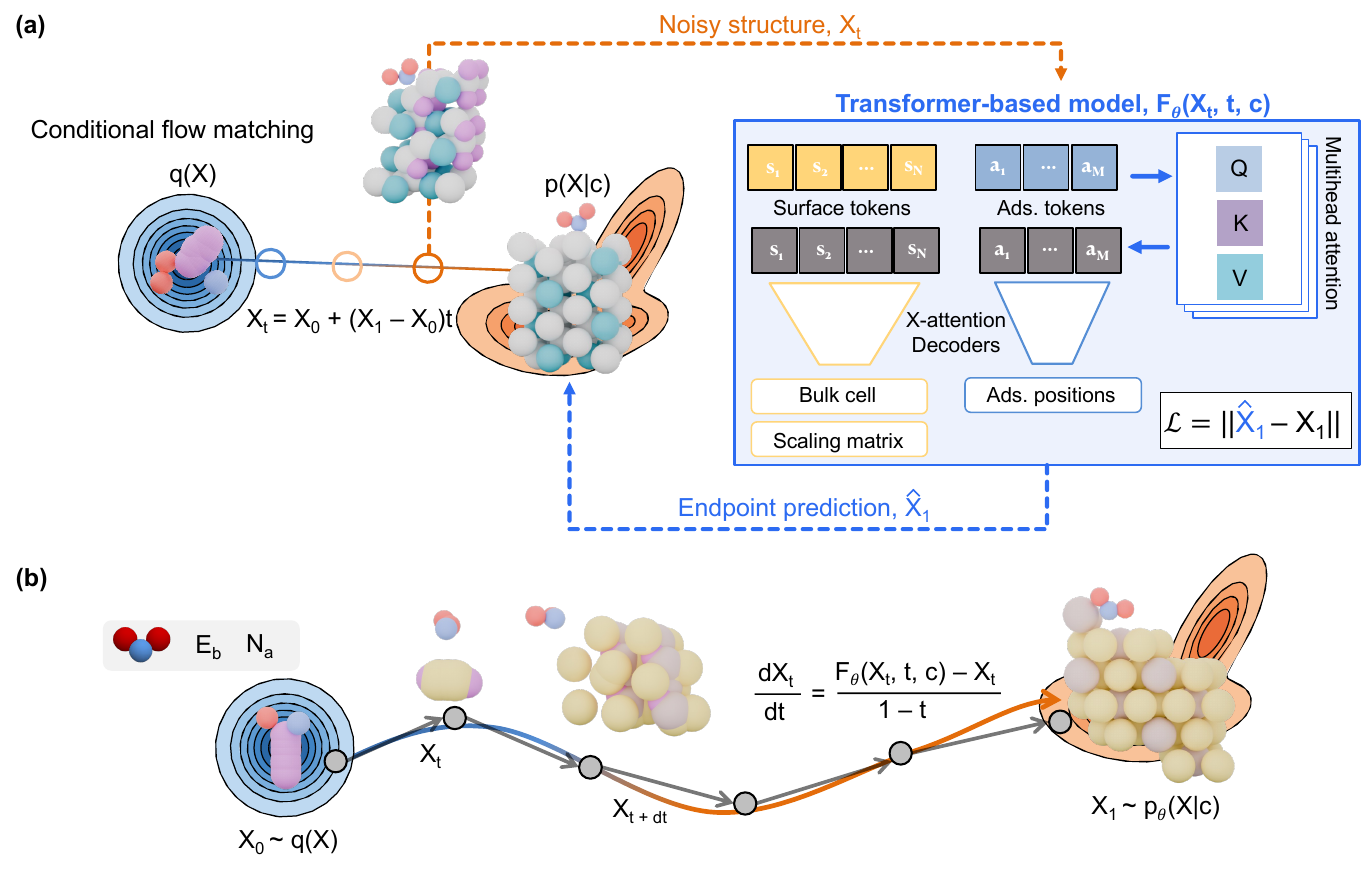}
    \caption{\textbf{Overview of GACE architecture for training and generation.}
    \textbf{(a)} During training, noisy structures $\bm{X}_t$ are formed by linearly interpolating between a Gaussian prior, $\bm{X}_0 \sim q(\bm{X})$, and an adsorbate--catalyst structure from OC20, $\bm{X}_1 \sim p(\bm{X} \mid c)$, where $c = (A, E_\text{bind})$ and $A$ is the adsorbate and $E_\text{bind}$ is the adsorbate binding energy. Surface and adsorbate atoms are embedded as a joint token sequence, mixed through multi-head self-attention, and split into domain-specific cross-attention decoders that predict the factorized representation (bulk cell, scaling matrix, and adsorbate positions). The model is trained to predict the full adsorbate--catalyst structure,  $\hat{\bm{X}}_1$, with loss $\mathcal{L} = \lVert \hat{\bm{X}}_1 - \bm{X}_1 \rVert$.
    \textbf{(b)} During generation, given an adsorbate, a target binding energy $E_\text{bind}$, and a bulk cell size $N_\text{bulk}$, Gaussian noise is integrated along the learned velocity field to yield $\bm{X}_1 \sim p_\theta(\bm{X} \mid c)$.}
    \label{fig:gace}
\end{figure}

GACE formulates adsorbate--catalyst structure generation as a conditional flow matching (CFM) problem \cite{lipman_flow_2023}, where structures are generated and conditioned jointly on adsorbate identity and binding energy. As shown in \textbf{Fig. \ref{fig:gace}a}, our CFM model learns the mapping between a Gaussian distribution and the target data distribution, which consists of catalyst surfaces with bound adsorbates \cite{lipman_flow_2023}. To learn this mapping, a transformer-based model is trained to recover the target adsorbate--catalyst structure from noisy intermediate states. Such noisy states are formed by linearly interpolating between Gaussian noise and the ground-truth structure from the dataset.

GACE adapts the ZATOM-1 transformer architecture to jointly model catalytic surfaces and adsorbate species \cite{morehead_zatom-1_2026}. ZATOM-1 is a multimodal flow matching model trained on both bulk crystals and molecules. GACE begins with a learned understanding of molecular and material structures by initializing its shared weights with ZATOM-1's pretrained weights. The model is then subsequently adapted for heterogeneous catalysis and retrained on 460k adsorbate--surface configurations from Meta's Open Catalyst 2020 (OC20) dataset \cite{chanussot_open_2021}. Whereas ZATOM-1 generates either bulk crystals or molecules, GACE extends this architecture by directly coupling the generation of the two modalities to handle adsorbate--catalyst systems via modality-specific cross-attention mechanisms. In the architecture, catalyst and adsorbate atoms are embedded as a single joint sequence, allowing information to mix across both domains through multi-head attention. The attended sequence is partitioned into surface and adsorbate atomic components, and subsequently, the decoder blocks process these representations via cross-attention to yield domain-specific outputs. More information on how the ZATOM-1~backbone was adapted is detailed in the Methods.

Along with a lean architecture for fast training and sampling, GACE employs a factorized representation of the OC20 dataset to reduce the complexity of generating adsorbate--catalyst structures \cite{kim_atommof_2026, kim_catflow_2026}. This representation decomposes each sample into three components: (1) a catalyst bulk cell (atom types, positions, and cell lattice), (2) a scaling matrix that repeats the bulk cell along all three lattice vectors to build the full surface, and (3) the adsorbate (atom types, positions). Overall, this representation reduces the average atom count in a system by approximately 76\% (see Supplementary Note 1 and Supplementary Figure 1). For more information on the factorized representation, refer to the Methods.

GACE generates adsorbate--catalyst structures conditioned on the adsorbate identity and target binding energy through a learned continuous mapping, shown in \textbf{Fig. \ref{fig:gace}b}. Starting from Gaussian noise, GACE solves an ordinary differential equation defined by the transformer model to iterate over noisy atomic configurations until they resemble an adsorbate--catalyst system. This generation process requires only a reference adsorbate structure, $\mathcal{S}_\text{ads}$, a target binding energy, $E_\text{bind}$, and a bulk cell size, $N_\text{bulk}$. Starting from the noisy state, the structure is refined through 100 Euler integration steps for continuous quantities and a Markov chain process for atom types. Each adsorbate--catalyst configuration is then rebuilt from the generated quantities of the factorized representation.

Following generation, we assessed the validity and the uniqueness of the generated samples. For this, we introduced an atomic-radius-aware criterion, where the interatomic distance between two atoms must exceed the scaled sum of their covalent radii. This takes the form $d_{ij} > \lambda(r_i + r_j)$, where $d_{ij}$ is the interatomic distance, $r_i$ and $r_j$ are the covalent radii of atoms $i$ and $ j$, and $\lambda$ is the covalent radius scaling factor. We set $\lambda = $ 0.75 based on the OC20 dataset (see Methods). Based on existing metrics, we also ensured that the cell volume was at least 0.10 \AA$^3$ and that the surface atoms contained at least one element between titanium and bismuth. Lastly, we assessed the uniqueness of the generated catalysts by comparing surfaces (without the adsorbate) for potential matches within the generated set using a modified version of \texttt{pymatgen}'s \texttt{StructureMatcher} algorithm to handle surfaces (\texttt{SurfaceMatcher}). More information on the development of the validity criteria and our surface matching algorithm can be found in the Methods.

\subsection{Generating valid and unique catalysts to match the training data distribution}
\label{sec:results-performance}

We first investigated the ability of GACE to generate valid and diverse adsorbate--catalyst configurations that reflect the underlying data distribution learned by the model. To accomplish this, we generated 48,000 adsorbate--catalyst configurations spanning both in-distribution (ID) and out-of-distribution (OOD) adsorbates (50/50 split), with target binding energies drawn from the corresponding validation sets. Structures were generated using three fixed bulk cell sizes, $N_\text{bulk} =$ 4, 8, and 12 atoms, along with bulk cell sizes drawn from the empirical bulk cell size distribution of OC20 (Supplementary Figure 1). Altogether, this yielded 192k generated samples in total. 

\begin{figure}[!t]
    \centering
    \includegraphics[width=1.00\linewidth]{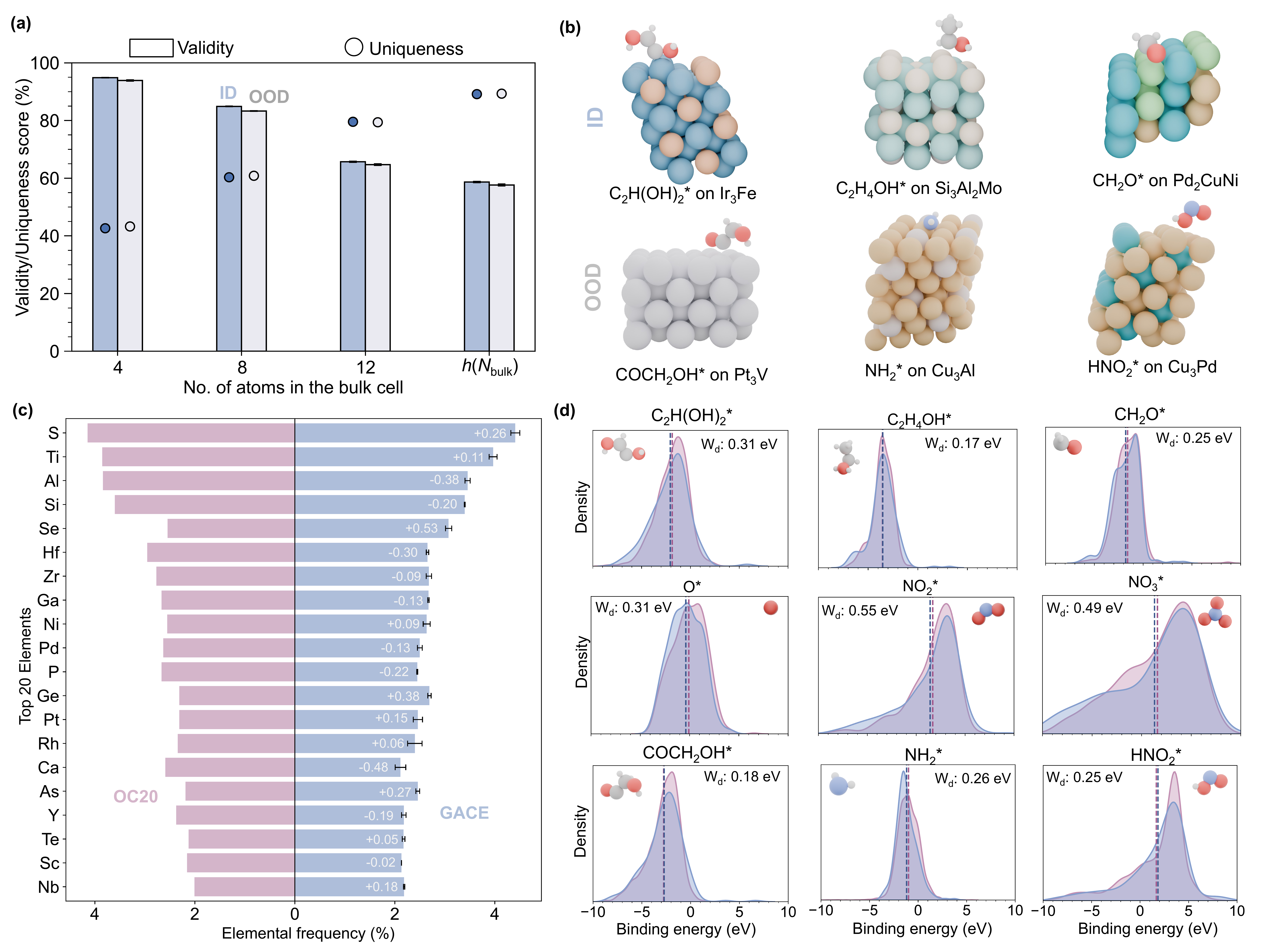}
    \caption{\textbf{Generative performance across in-distribution and out-of-distribution adsorbates.}
    \textbf{(a)} Validity (bars) and uniqueness (circles) of generated structures versus bulk cell size for ID (dark) and OOD (light) adsorbates. Scores are averaged across three model seeds for the generated adsorbate--catalyst configurations.
    \textbf{(b)} Representative generated structures for ID (top) and OOD (bottom) adsorbates.
    \textbf{(c)} Elemental frequency (averaged across three model seeds) of the 20 most common elements in OC20 (pink, left) and GACE-generated catalysts from various bulk cell sizes (blue, right). Annotations give the difference in percentage points (generated $-$ OC20).
    \textbf{(d)} Binding energy distributions of UMA-relaxed generated structures (blue) and OC20 (pink) for six ID adsorbates (top two rows) and three OOD adsorbates (bottom row) with inset Wasserstein distances (W$_d$) between the two distributions for bulk cell sizes sampled according to OC20's empirical cell-size distribution. Dashed lines represent the respective distribution means.}
    \label{fig2:gen_perf}
\end{figure}

The data in \textbf{Fig. \ref{fig2:gen_perf}a} demonstrates that GACE generates both valid and unique catalyst surfaces with a trade-off between structural validity and generative diversity as the bulk cell size increases. Surfaces generated from 4-atom and 8-atom bulk cells, the most common sizes in OC20, achieve high validity scores between 85 and 95\% but uniqueness scores below 61\%. Conversely, surfaces built from 12-atom cells, as well as those sampled according to OC20's empirical cell-size distribution, exhibit the opposite trend, where the validity drops to about 65 and 58\%, mainly due to atom overlap, and the uniqueness is between 80\% and 90\%. The exact validity and uniqueness scores for each bulk cell size can be found in Supplementary Table 3.  Overall, these trends remain consistent across both ID and OOD adsorbates and compare with or exceed the performance of existing generative models for heterogeneous catalysis, despite GACE having 60\% fewer parameters \cite{kim_catflow_2026, doo_catalyst_2026}. Refer to Supplementary Note 4 for a comparison of GACE to existing models. 

Re-evaluating the diversity and validity among samples generated across nine ID and OOD adsorbates (comparing only catalysts that share the same adsorbate) revealed uniqueness scores exceeding 90\% for $N_\text{bulk}=4$ (see Supplementary Table 4). Therefore, although smaller bulk cells constrain the absolute combinatorial space of atomic configurations, they do not necessarily limit the diversity of the generated catalysts within adsorbate classes. Furthermore, Supplementary Figure 2 shows that per-adsorbate uniqueness systematically decreases with the generated sample count for $N_\text{bulk}=4$ while the number of unique surfaces grows without saturation up to 10,000 samples. Therefore, as long as the per-adsorbate uniqueness remains high, which is realistic at sample counts less than 5,000, GACE can still use small bulk cells to generate materials for target reactions. This is particularly important as smaller cells (1) mitigate structures with unphysically short interatomic distances, which can lead to strong repulsive interactions during structure relaxation, and (2) reduce complex alloys containing many different elements, which may present additional challenges for synthesis and validation.

In addition to structural uniqueness, we found that GACE generates chemically diverse catalysts while closely reproducing the elemental distribution of OC20. Representative generated (unoptimized) structures are shown in \textbf{Fig. \ref{fig2:gen_perf}b} and the distribution of elements among generated structures is compared to OC20 in \textbf{Fig. \ref{fig2:gen_perf}c}. Generated samples contain well-established catalytic metals, such as copper, palladium, platinum, and iron, with some catalysts (Ir$_3$Fe, Cu$_3$Pd, Pt$_3$V) already being experimentally fabricated \cite{da_development_2023, yin_growth_2023, rani_electrochemical_2026}. Other generated catalysts demonstrate the prevalence of elements like hafnium, zirconium, and gallium (Supplementary Figure 3). Although such elements are less commonly used in practical heterogeneous catalysis, they are well represented in both OC20's database and among generated catalysts, as demonstrated in \textbf{Fig. \ref{fig2:gen_perf}c}. Other elements frequently found in OC20, including titanium, aluminum, silicon, and sulfur, occur with similar frequencies among the generated samples, indicating strong similarities between the elemental distributions of GACE and OC20. Direct comparison of the elemental distributions further supports their similarity, with computed Shannon entropies of 3.874 nats and 3.881 nats, respectively. Furthermore, a small Jensen-Shannon divergence of 0.0016 nats confirms the two distributions are highly similar.

GACE broadly reproduces the binding energy distributions of the underlying OC20 data for various adsorbates. Using UMA \cite{wood_uma_2025} (see Supplementary Table 5 for a discussion on relaxation convergence), we optimized GACE-generated structures from sampled bulk cell sizes (i.e., $N_\text{bulk} \sim h_\text{OC20}(N_\text{bulk})$) and overlaid the computed binding energies onto the OC20 distribution for each adsorbate, as shown in \textbf{Fig. \ref{fig2:gen_perf}d}. A breakdown of the distributional overlap versus bulk cell size can be found in Supplementary Table 6.  For GACE-generated samples, distributional overlap with OC20 is present for both simple molecules, such as NH$_2$* and O*, and more complex ones, such as C$_2$H$_4$OH*. Furthermore, all three OOD adsorbates examined, COCH$_2$OH*, NH$_2$*, and HNO$_2$*, achieve distributional overlap comparable to that of the ID adsorbates, indicating that GACE's binding energy conditioning generalizes to unseen chemistry. Wasserstein distances, calculated for each distribution, indicate similarity between the two distributions across the majority of adsorbates ($W_\text{d} \le 0.31$~eV). Conversely, NO$_3$* and NO$_2$* show larger Wasserstein distances of 0.49~eV and 0.55~eV, respectively. In these cases, \textbf{Fig. \ref{fig2:gen_perf}d} shows that GACE tends to concentrate its mass toward more negative binding energies compared to OC20 samples. Deviation from the underlying OC20 distribution across all adsorbates is related to the conditioning performance of the model. While the binding energies of the generated structures shift systematically with the conditioning value, they have considerable variance around their target values. We attribute this both to the difficulty of the inverse mapping and to the tendency of GACE to favor binding energies that are densely represented in the training data. Refer to Supplementary Note 7 for a discussion on conditioning performance. 

\subsection{Generating valid, unique, and novel catalysts with desired target binding energies}
Because high catalytic performance across many reactions is typically determined by narrow ranges of adsorbate binding energies \cite{mao_computational_2021}, we evaluated the ability of GACE to generate diverse catalyst candidates conditioned on the same target binding energy. We generated 10,000 catalyst candidates each for NH$_2$*, NO$_2$*, and O* at target binding energies corresponding to the mean and standard deviation of their respective OC20 distributions (30,000 candidates total per adsorbate). These adsorbates were selected because their binding energies serve as key descriptors in various catalysis reactions, including ammonia synthesis \cite{han_ammonia_2022}, nitrate and nitrite reduction \cite{murphy_elucidating_2023}, and the oxygen evolution reaction \cite{norskov_origin_2004}. 

\begin{figure}[!t]
    \centering
    \includegraphics[width=1.00\linewidth]{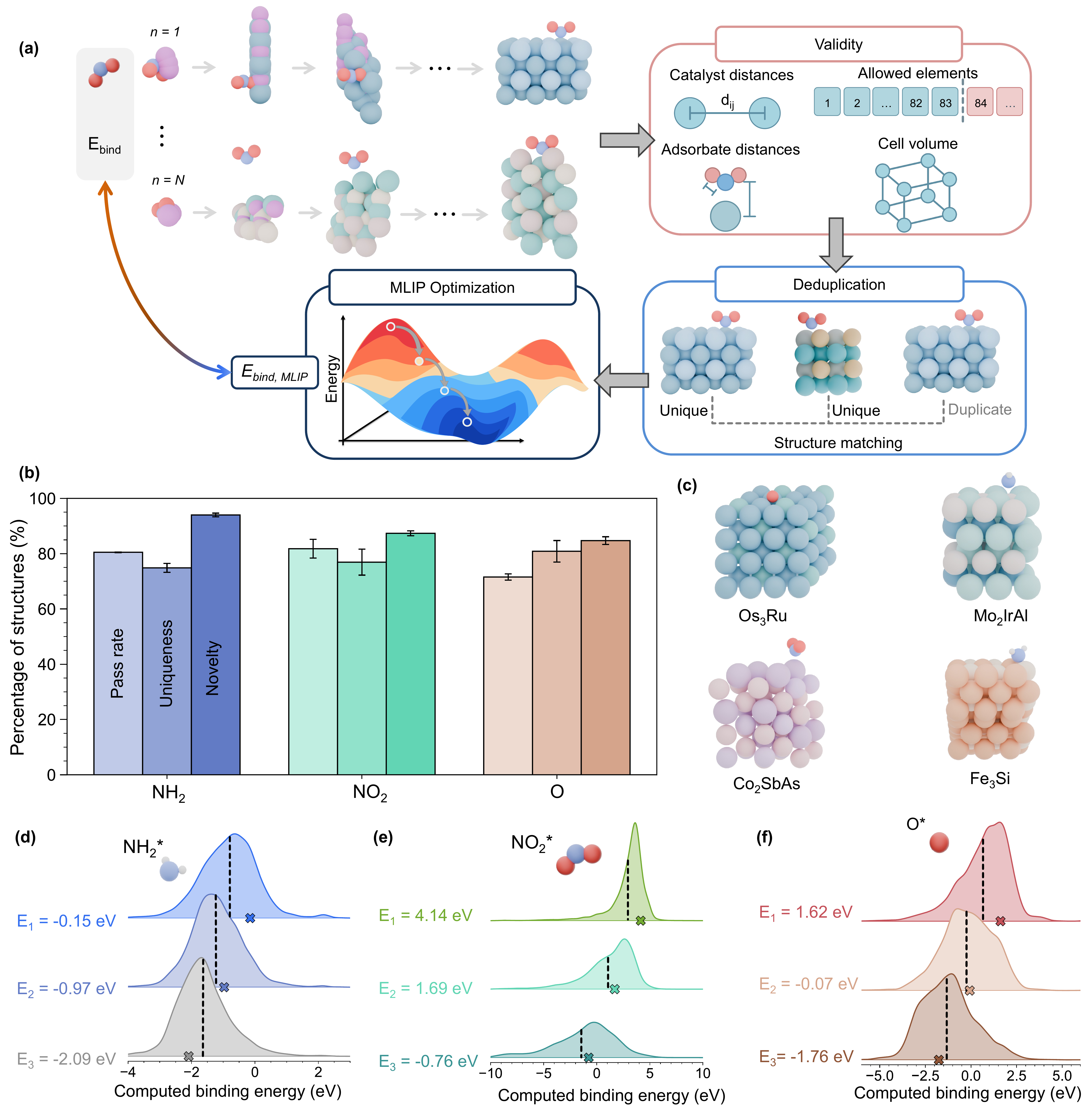}
    \caption{\textbf{Inverse design pipeline for generating valid, unique, and novel catalyst candidates.}
    \textbf{(a)} Pipeline begins with structure generation conditioned on the adsorbate and $E_\text{bind}$. Following generation, candidates are screened for validity based on interatomic distances, atom types, and cell volume, deduplicated for degenerate adsorbate--catalyst configurations, and relaxed with an MLIP (UMA) to compute $E_\text{bind}$.
    \textbf{(b)} Pipeline pass rate, uniqueness, and novelty for NH$_2$*, NO$_2$*, and O*, where all structures are generated from 4-atom bulk cells. Error bars are across the three target binding energies, and uniqueness and novelty on all systems within 0.30~eV of the target binding energy.
    \textbf{(c)} Representative novel catalysts (with adsorbates) that are structurally unique (top) or compositionally unique (bottom) from all surfaces in the OC20 training set. 
    \textbf{(d--f)}Distributions of computed binding energies of generated candidates conditioned on three target binding energies (E$_1$, E$_2$, E$_3$) for NH$_2$*,  NO$_2$*, and O*. Crosses mark the target E$_\text{bind}$, and dashed lines mark the mean computed E$_\text{bind}$ of each distribution.}
    \label{fig:pipeline}
\end{figure}

All generated catalysts were processed through a screening pipeline that combines validity checks, deduplication, and MLIP-based optimization. We built this pipeline to ensure that all generated samples for a given target are valid, unique, and near the target binding energy. As illustrated in \textbf{Fig. \ref{fig:pipeline}a}, the pipeline begins by screening each generated structure for geometric and physical validity based on interatomic distances, atom types, and unit cell volume. Valid candidates then undergo deduplication, where adsorbate--catalyst configurations are compared directly. Consequently, configurations featuring identical catalysts but distinct adsorbate binding positions are treated as unique. All valid and unique adsorbate--catalyst configurations are relaxed using UMA and binned according to the deviation of their computed binding energy from the target value. Following generation and pipeline filtering, we assessed the uniqueness and novelty of the generated (unrelaxed) surfaces by using our surface matching algorithm (see Methods). We evaluated the per-adsorbate structural similarity among the generated surfaces without their adsorbate (uniqueness) and between the generated surfaces and the OC20 surfaces paired with the same adsorbate across the training and validation sets (novelty). The novelty analysis probes whether a forward screening on an adsorbate of interest in OC20 would reveal similar catalysts generated by GACE. For further details on the pipeline and computing uniqueness and novelty metrics, refer to the Methods.

The data in \textbf{Fig. \ref{fig:pipeline}b} demonstrates that GACE-generated structures maintained overall pipeline pass rates (i.e., valid, unique, and converged optimization) between 70\% and 80\% across all adsorbates and binding energies. This yielded 6,900--8,300 valid and unique structures per evaluation set. Across the pipeline stages, approximately 95\% of the generated structures met all geometric and physical validity criteria. The deduplication algorithm step was the most restrictive filter, removing an average of 16\% of candidates. Finally, UMA-based relaxation discarded only 2\% to 6\% of structures. Together, these results demonstrate GACE's robustness in yielding plausible, non-redundant adsorbate--catalyst configurations. This reliability is particularly notable given that all candidate structures within a batch were generated under identical conditioning labels (binding energy and molecule), a setup that inherently carries a high potential for sample duplication. Consequently, while dedicated stochastic sampling algorithms can be used to promote sample diversity, variation in the Gaussian prior ($\bm{X}_0 \sim \mathcal{N}(\bm{0}, \bm{I})$) alone provides sufficient structural diversification. Refer to Supplementary Table 8 for a full breakdown of the pipeline and post-hoc analysis metrics. 

Across adsorbates, GACE generated both unique and novel catalytic materials, as demonstrated by \textbf{Fig. \ref{fig:pipeline}b}. Surface uniqueness scores were 74.9\%, 76.9\%, and 80.9\% for NH$_2$*, NO$_2$*, and O* adsorbates. This implies that roughly 19--25\% of the generated candidates feature distinct adsorbate binding placements on identical catalyst surfaces. Nonetheless, these configurations are retained as valid candidate structures because a single catalyst surface can realistically present multiple symmetry-inequivalent binding sites with equivalent target binding energies. Compared with the OC20 surfaces paired with the same adsorbate across the training and validation sets, novelty scores were 94.0\%, 87.7\%, and 84.7\% for NH$_2$*, NO$_2$*, and O*, respectively, signifying that the generated catalysts are substantially distinct from known catalysts for that adsorbate. However, when compared against all surfaces in the OC20 training set regardless of adsorbate, roughly 71--77\% of the generated surfaces have a match, indicating that GACE largely generates new adsorbate--surface pairs rather than new materials altogether. Nonetheless, 11--14\% of the generated surfaces have compositions absent from the OC20 training set completely. Structurally and compositionally unique catalysts are shown in \textbf{Fig. \ref{fig:pipeline}c}.

Computed binding energy distributions of adsorbate--catalyst systems generated by GACE shift systematically with the target binding energy, as shown in \textbf{Fig.~\ref{fig:pipeline}d--f}. Furthermore, Supplementary Figure 5 shows that the binding energy value also shifts the elemental distribution among generated materials, with negative binding energies yielding non-noble catalysts containing Ti, Hf, and Zr, and positive binding energies yielding noble elements, like Pd, Pt, and Ag. However, the distributions in \textbf{Fig.~\ref{fig:pipeline}d--f} also show that the samples do not collapse onto the target binding energy, but rather distribute around it with standard deviations ranging from 0.99 eV to 2.91 eV. Precise property conditioning remains a persistent challenge for generative models in materials science \cite{jin_molguidance_2025, park_guiding_2026}. While this limits single-shot accuracy, it does not prevent GACE's application to property-aware inverse design. Because the samples are centered on the target binding energy, we can mass-generate samples and down-select those within the desired threshold, requiring far fewer samples than unconditional generation followed by filtering.

\subsection{Uncovering established and new catalysts for the hydrogen evolution reaction}
To evaluate whether GACE can rediscover established catalysts and identify new candidates, we applied it to the hydrogen evolution reaction (HER) \cite{greeley_computational_2006}, where well-established activity descriptors provide a benchmark for high-performing materials. We generated 10,000 H-adsorbed catalyst structures conditioned on a target binding energy of $-0.27$~eV, which corresponds to the $\Delta G_\text{H*} \approx 0$~eV optimum of the HER volcano \cite{greeley_computational_2006, tran_active_2018}. All candidates were filtered through the pipeline in \textbf{Fig.~\ref{fig:pipeline}a}, and 74.1\% passed all criteria, leaving 7,413 adsorbate--catalyst configurations.

\begin{figure}[!t]
    \centering
        \includegraphics[width=1.00\linewidth]{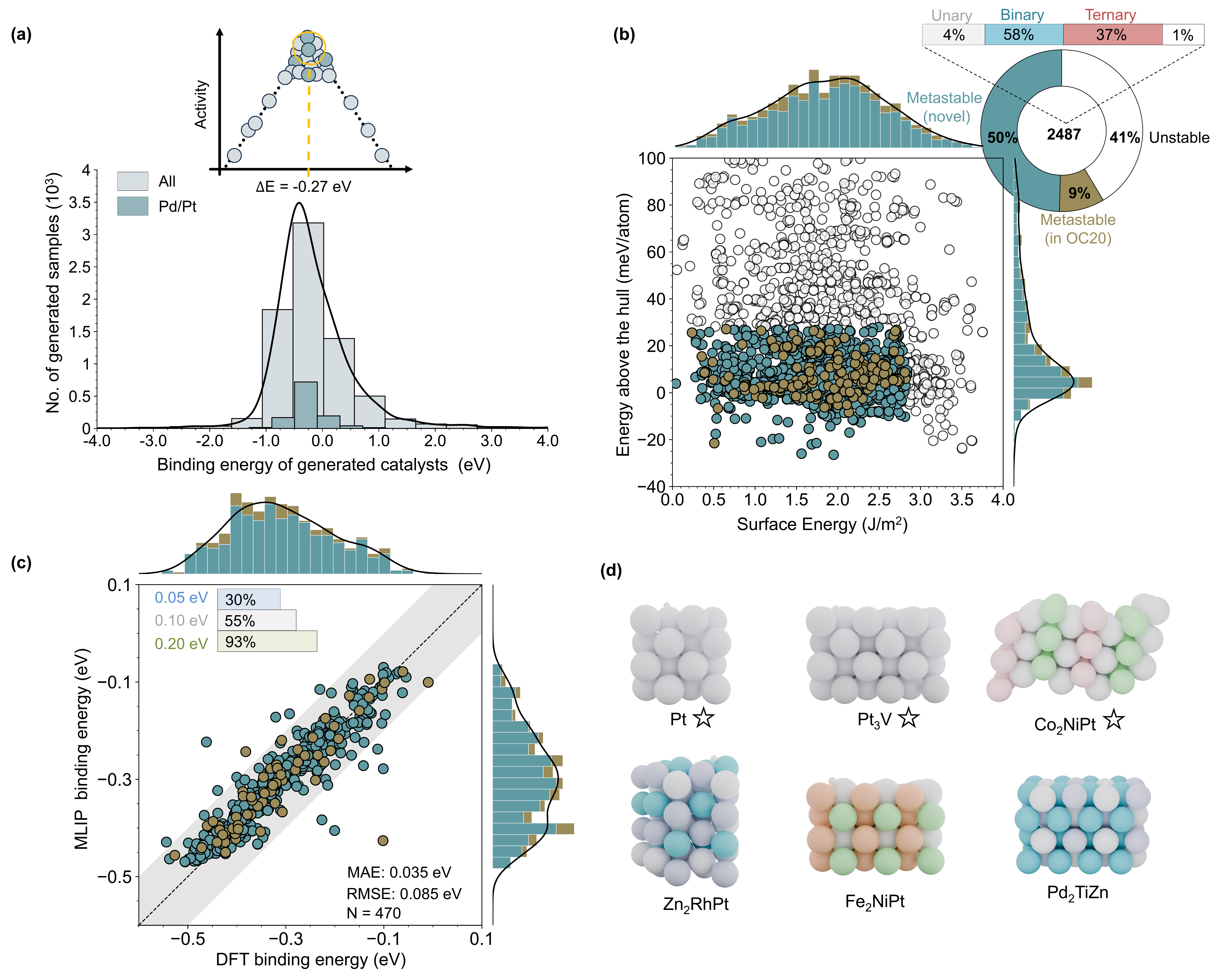}
    \caption{\textbf{Sampling high-activity regions for the hydrogen evolution reaction.}
    \textbf{(a)} Distribution of binding energies for catalysts generated at the volcano apex ($\Delta G_\text{H*} = 0$~eV, inset), for all candidates (light) and the Pd/Pt-containing subset (dark). All catalysts are generated from 4-atom bulk cells. 
    \textbf{(b)} Energy above the convex hull versus surface energy for 2,487 generated catalysts. Candidates are classified as metastable and present among H-bound structures in OC20 (gold), metastable and novel (blue), or unstable (open). Inset: class fractions and the compositional breakdown of all generated catalysts.
    \textbf{(c)} Parity of MLIP- and DFT-computed binding energies for metastable candidates (shaded band, $\pm$0.10~eV). Inset, fraction of candidates within 0.05, 0.10, and 0.20~eV of the target binding energy.
    \textbf{(d)} Representative metastable candidates; stars denote materials found in existing literature for HER.}
    \label{fig:her_volcano}
    \end{figure}

GACE enriches the generated catalyst population near the target H-binding energy with diverse candidates. As shown in \textbf{Fig.~\ref{fig:her_volcano}a}, 34\% of the relaxed candidates fall within 0.20~eV of the target binding energy of $-0.27$~eV, approximately a four-fold higher hit rate than the $\sim$8\% reported in forward screening HER studies \cite{tran_active_2018, ishikawa_heterogeneous_2022}. The 2,489 candidates in this range are comprised of 4\% unary, 58\% binary, and 37\% ternary alloys, with 82\% of the surfaces being structurally unique and 29\% containing Pd or Pt. Although Pd and Pt are among the most active HER catalysts, both are scarce and costly platinum-group metals. We therefore focused our analysis on Pd/Pt alloys that could reduce precious-metal loading. Overall, the composition of the generated catalysts reaffirms GACE's ability to populate high-activity regions with diverse catalysts containing HER-relevant elements. 

In addition to favorable H-binding energies, GACE generates diverse and novel catalysts that satisfy bulk and surface metastability criteria. Because the factorized representation used during generation gives direct access to both the bulk crystal and the surface, we evaluated the metastability of each generated sample using EquiformerV2 (see Methods for more information on computing these metrics). As shown in \textbf{Fig.~\ref{fig:her_volcano}b}, 59\% of the 2,487 candidates (2 surface energies did not converge) were classified as metastable, defined as an energy above the convex hull $\Delta E_\text{hull} < 28$~meV/atom and a surface energy $\gamma_s < 2.84$~J/m$^2$ \cite{tolborg_free_2022}. A small number of candidates have slightly negative $\Delta E_\text{hull}$ values, which are comparable to the $\sim$20~meV/atom error of the MLIP and therefore do not necessarily indicate structures below the convex hull \cite{barroso-luque_open_2024}. The 1,457 metastable candidates retain a composition distribution similar to that of all 2,489 candidates with 63\% bimetallic alloys (vs.\ 58\% across all structures) and 33\% trimetallic alloys (vs.\ 37\%), indicating that the metastability criteria do not strongly bias generation towards unary or binary alloys. Lastly, we found that 85\% of the metastable candidates have no match to any H-bound catalyst in OC20 (training and validation). 

DFT calculations on 470 out of the 525 metastable Pd/Pt alloys in the generated set confirm both that GACE generates structures near the target binding energy and that UMA accurately predicts their binding energies. The remaining 55 candidates from the generated set did not converge within the allocated time limit and therefore were excluded from further analysis, yielding a 90\% convergence rate of UMA-optimized structures. As shown in \textbf{Fig.~\ref{fig:her_volcano}c}, 93\% of the converged candidates have DFT-computed binding energies within 0.20~eV of the $-0.27$~eV target, and 30\% fall within 0.05~eV. For the 470 alloys, UMA binding energies agree closely with DFT, with a mean absolute error of 0.035~eV. Overall, the strong agreement between DFT and UMA on the generated set signifies GACE's ability to identify physically plausible catalysts that are not far off the training data manifold used for training MLIPs. 

Of the 109 unique catalysts within 0.05~eV of the target, GACE rediscovered experimentally established HER catalysts, including Pt, Pt$_3$V, and Co$_2$NiPt (\textbf{Fig.~\ref{fig:her_volcano}d}). Pt is the benchmark HER catalyst and lies at the optimum of the volcano plot \cite{greeley_computational_2006,gao_optimizing_2023}, while Pt$_3$V and Co--Ni--Pt alloys have been proposed and experimentally studied as promising alternatives \cite{da_development_2023, pan_integration_2023}. GACE also generated several other Ni-, Pd-, and Sn-containing alloys that have been experimentally studied for HER \cite{gao_optimizing_2023,jiang_efficient_2022}.  We collected these candidates by downselecting from the 72\% unique Pd/Pt alloys, keeping the surface with the lowest overall hydrogen binding energy among its duplicates. The full set of structures is provided in Supplementary Data. Because GACE was conditioned only on the target binding energy, recovering these materials suggests that the model has learned physically meaningful relationships between catalyst structure and H-binding, lending confidence to the less-explored candidates discussed below.

Beyond rediscovering established HER catalysts, GACE identified less-explored trimetallic alloys among the 109 unique surfaces, including Zn$_2$RhPt, Fe$_2$NiPt, and Pd$_2$TiZn (\textbf{Fig.~\ref{fig:her_volcano}d}). The three surfaces are metastable and structurally distinct from the H-bound surfaces in OC20. In fact, the Zn$_2$RhPt and Fe$_2$NiPt compositions are absent from the set of H-bound surfaces entirely, whereas Pd$_2$TiZn appears in the set of H-bound structures but in structurally different configurations. Although these exact compositions have not been studied for HER, related systems support their potential activity. Zn alone is inactive for HER \cite{wang_screening_2024}, but alloying Zn with Pt or Pd combines Pt/Pd sites that favor H adsorption with Zn sites that promote H$_2$ desorption \cite{wang_ultrafast_2025}. Similarly, Fe--Ni--Pt alloys, analogous to the Co--Ni--Pt catalysts above, are active for HER when embedded in a nitrogen-doped carbon matrix \cite{pan_constructing_2024}. Altogether, these results show that conditioning on a single activity descriptor allows GACE to generate metastable and novel catalysts that are enriched near the target binding energy, while both recovering known HER catalysts and proposing lower precious-metal alternatives.

\subsection{Generating high-activity catalysts for electrocatalytic nitrate reduction}
To assess the applicability of GACE to more complex, less-studied chemistry, we applied it to catalyst discovery for electrocatalytic nitrate reduction (ENR). ENR is a promising route to remove nitrate from contaminated water while producing desired chemicals such as ammonia or hydroxylamine \cite{halder_recent_2025}. Prior work has shown that ENR catalyst activity is related to the binding energies of both atomic oxygen (O) and nitrogen (N) \cite{liu_activity_2019, wang_increasing_2021}. These descriptors define a three-dimensional response surface of catalytic activity that changes substantially with the applied electrochemical potential. For example, Cu and Rh catalysts are active at 0.0 V vs. the reversible hydrogen electrode (RHE), whereas Pd and Pt catalysts are active at 0.20 V vs. RHE. Furthermore, the typical operating conditions of ENR constrain the design space to catalyst compositions that do not degrade or undergo extensive oxidation. Consequently, experimental and computational studies focus on platinum group elements (Pt, Rh, Ru, Pd) and transition metals such as Ni, Fe, and Co \cite{liu_activity_2019, wang_increasing_2021, halder_recent_2025}. Because of these challenges, catalyst design for ENR remains largely limited to a small set of well-studied metals and alloys.

\begin{figure}[!t]
    \centering
    \includegraphics[width=1\linewidth]{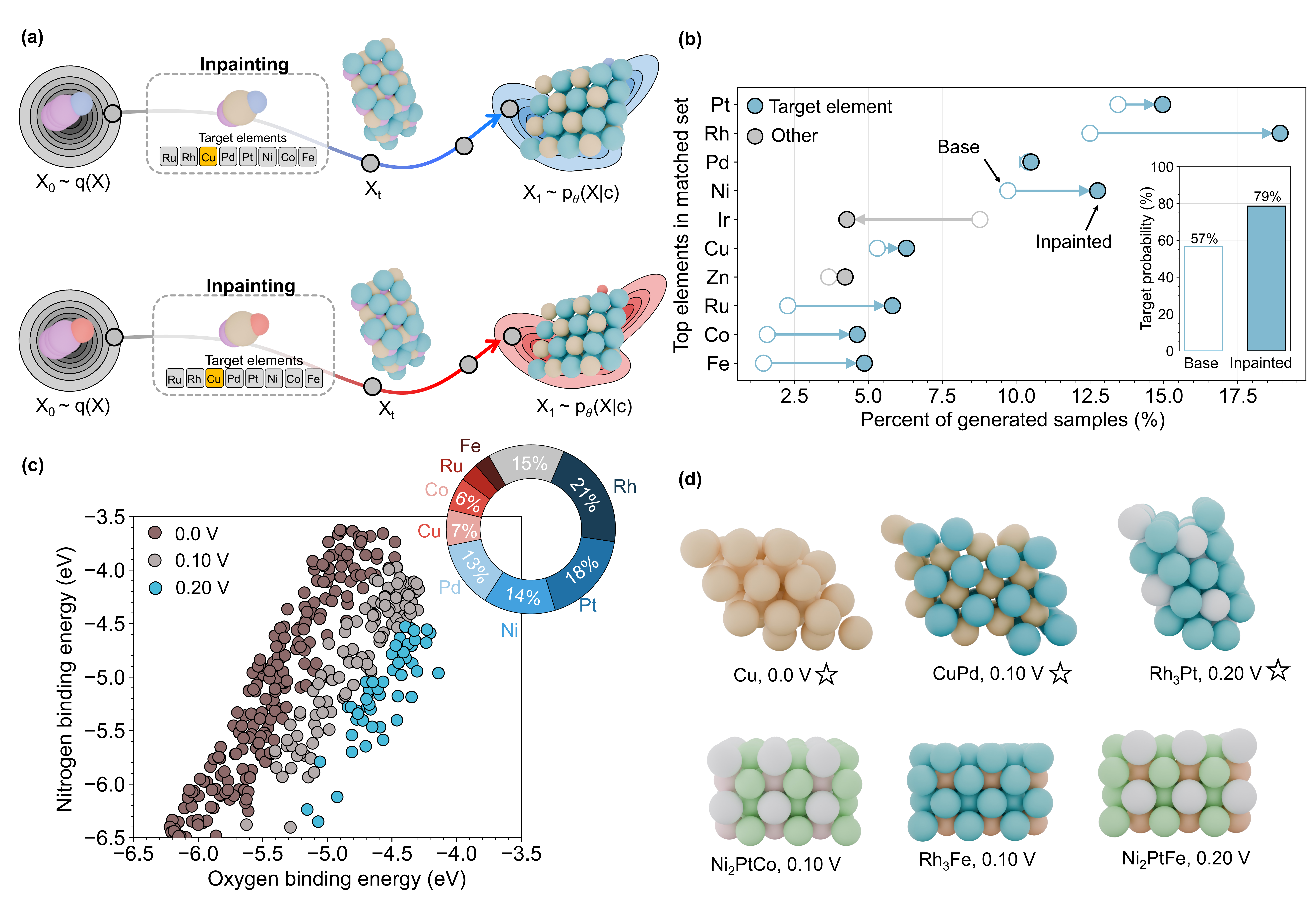}
    \caption{\textbf{Steering generation toward target elements with compositional inpainting for nitrate reduction.}
    \textbf{(a)} Schematic of inpainting during flow matching, showing that before the sample is transported from the prior $\bm{X}_0 \sim q(\bm{X})$ through $\bm{X}_t$ to $\bm{X}_1 \sim p_\theta(\bm{X} \mid c)$, the identity of one atom is set to one of the target elements.
    \textbf{(b)} Percent of generated samples whose majority element is each of the ten most frequent elements in the matched set, for base (open) and inpainted (filled) generation. Target elements are in blue and all other elements in gray. Inset: probability that a generated sample's majority element is a target element. All catalysts are generated from 4-atom bulk cells. 
    \textbf{(c)} Nitrogen versus oxygen binding energies computed from UMA for 362 metastable inpainted candidates, colored by the applied potential (0.0, 0.10, and 0.20~V). Inset, plotted candidates grouped by their majority target element.
    \textbf{(d)} Representative candidates, labeled by composition and operating potential, where the star indicates existing experimental work.}
    \label{fig:enr_volcano}
\end{figure}

To examine GACE's ability to navigate a multi-descriptor catalyst design space and propose ENR-relevant catalysts, we built a multi-adsorbate framework in which N-bound and O-bound catalysts are generated independently, each within its optimal binding energy region (N: [$-6.5$, $-3.6$]~eV; O: [$-6.3$, $-4.0$]~eV) across three applied potentials (0.0 V, 0.10 V, and 0.20 V vs. RHE) \cite{liu_activity_2019, wang_increasing_2021}. Supplementary Note 9 details how we derived these binding energies and identified active candidates at each potential. To bias generation toward ENR-relevant elements (Ru, Rh, Cu, Pd, Pt, Ni, Co, and Fe), we implemented a compositional inpainting algorithm (\textbf{Fig.~\ref{fig:enr_volcano}a}). With probability $p_\text{unmask}=0.50$, one randomly chosen surface atom is fixed to an element drawn uniformly from this set, and the model generates the remaining structure around it. This biases the elemental composition of the generated catalysts while preserving structural and compositional diversity. Of 10,000 generated samples per adsorbate, 4,401 N-bound (44\%) and 3,963 O-bound (40\%) catalysts passed the generation pipeline and fell within the target binding energy range. 75.3\% and 74.0\% of the N-bound and O-bound catalysts, respectively, are unique surfaces. 

By matching independently generated N- and O-bound catalysts, we identified 911 distinct surfaces that satisfy both adsorption-energy criteria. To achieve this following generation, we applied our surface matching algorithm to match N- and O-bound catalysts after removing the adsorbate. This yielded 3,792 matching N- and O-bound pairs that passed all pipeline criteria and fell within the desired N and O binding energy regions. Of the matched set, 38\% of N-bound surfaces match one or more O-bound catalysts (i.e., on average each N-bound surface matched to 2 O-bound surfaces). This yielded 1,685 N-bound catalysts, of which 54\% (911) the surface-matching algorithm considers distinct. Because GACE produces unique N-bound and O-bound surfaces prior to this matching (75.3\% and 74.0\%), the reduction in surface uniqueness in the matched set is an artifact and limitation of the matching framework itself. However, despite this limitation, we still find this matching algorithm efficient and generalizable when sampling catalysts within multi-descriptor design spaces, as opposed to retraining a model conditioned on multiple binding energies. 

The data in \textbf{Fig.~\ref{fig:enr_volcano}b} shows that the inpainting algorithm increased the share of matched catalysts dominated by ENR-relevant metals compared to unbiased generation. Specifically, the figure reports for each element the percentage of matched catalysts in which it is the majority component. The largest gains are for Fe (3.4$\times$), Co (2.9$\times$), and Ru (2.6$\times$), with moderate 1.1--1.5-fold increases for Pt, Cu, Rh, and Ni, and little change for Pd. Overall, the algorithm increased the probability that a catalyst contains at least one target element in the majority from 57\% in the unbiased set to 79\% in the inpainted set, as shown by the inset in \textbf{Fig.~\ref{fig:enr_volcano}b}. While inpainting can increase the likelihood of duplicate structures, we found that it only minimally lowers structural uniqueness (58\% vs 54\%) compared with unbiased generation. This small decrease in uniqueness is offset by the 101 additional catalysts in the matched set due to the inpainting. Altogether, this indicates that inpainting offers a simple, training-free way to control the elemental composition of generated materials. A full comparison of unbiased versus inpainted generation is detailed in Supplementary Table 9. 

After matching, roughly 362 distinct catalysts populated the high-activity region across all three potentials while satisfying the metastability criteria (Supplementary Figure 8). Of the 1,682 N-bound surfaces (3 surface energies did not converge), roughly 68\% are metastable, slightly higher than for the HER catalysts. Evaluating metastability per unique composition gives a similar rate of 65\%, which indicates that duplicate surfaces do not inflate our stability results. From here, we downselected potential candidates by using their MLIP-computed binding energies to classify them into one of the high-activity regions at 0.0, 0.10, and 0.20~V vs. RHE (see Supplementary Figure 9 for DFT validation). The populated activity map is shown in  \textbf{Fig.~\ref{fig:enr_volcano}c}, where each point represents a distinct surface that achieved the lowest N and O binding energy among all identical surfaces in the generated set. The 362 candidates are comprised of 7\% unary, 68\% binary, and 25\% ternary alloys. The increase in the percentage of binary alloys relative to the HER candidates is likely an artifact of the matching framework, since independently generated N-bound and O-bound surfaces are more likely to coincide for a binary alloy than for a ternary alloy. Furthermore, Rh, Pt, Ni, Pd, Cu, Co, Fe, and Ru comprise the majority of elements among the generated surfaces 85\% of the time. The remaining 15\% are metals outside the targeted list. The 362 generated structures can be found in Supplementary Data.

Among the generated set, GACE uncovered catalytically active materials, including Cu (0.0 V vs. RHE) \cite{phillips_electrochemical_2026}, CuPd (0.10 V vs. RHE) \cite{rani_electrochemical_2026, gao_breaking_2022}, and Rh$_3$Pt (0.20 V vs. RHE) \cite{da_cunha_reaction_2000}, all of which have been studied experimentally. Recently, there has been interest in Co- and Ni-based alloys for ENR \cite{chandra_majhi_-tandem_2025, chang_cobalt-based_2025}, but these have mainly been confined to bimetallic alloys. Based on this interest, we present our most promising GACE-generated catalysts in \textbf{Fig. \ref{fig:enr_volcano}d}, which include trimetallic alloys, like Ni$_2$PtCo and Ni$_2$PtFe, which are active at 0.10 V and 0.20 V vs. RHE, as well as bimetallic alloys, such as Rh$_3$Fe. All three were found to be structurally distinct from the N-bound and O-bound catalysts in OC20, with only a matching composition for Rh$_3$Fe in the dataset. Altogether, this demonstrates that GACE can navigate a multi-descriptor, potential-dependent design space, rediscovering known ENR catalysts while proposing new compositions beyond the small set of metals and alloys that has dominated ENR studies.

\section{Discussion}
GACE introduces a broader paradigm shift in heterogeneous catalysis from forward screening towards direct sampling of the design space applicable to the target reaction. This shift will accelerate the discovery and design of catalysts for reactions beyond just electrocatalysis. GACE can be readily fine-tuned or retrained for more complex materials, including oxide catalysts and high-entropy alloys, given accessible data. Additionally, implementing GACE into an agentic pipeline would allow for rapid generation and theoretical assessment of candidates, even for these more complex surfaces. Altogether, with experimental fabrication and testing, GACE can be used to enhance sustainable production of fuels and fertilizer, as well as pollution remediation. 

Although GACE and other conditional generative models can streamline the inverse design pipeline for molecules and materials, they are fundamentally limited by their ability to produce novel and unique candidates that align with the target property. Overall, GACE's conditioning accuracy, measured as the fraction of generated structures within 0.30~eV of the target binding energy, ranges from 14\% to 31\% depending on the adsorbate (Supplementary Figure 4). This is consistent with broader trends among conditional generative models, which generally struggle to propose candidates that adhere closely to their target property \cite{jin_molguidance_2025, zeng_propmolflow_2026}. While this did not pose significant limitations due to mass generation of structures enabled by the sampling speed of the model, we denote this as a significant area of improvement for conditional generative models that could drastically improve their efficiency. Existing techniques have been proposed to enhance conditioning performance, including classifier-free guidance \cite{ho_classifier-free_2022} and adaptive layer normalization \cite{peebles_scalable_2023}, with only modest gains in conditioning adherence. Therefore, we conclude that any substantial improvement would most likely come with more involved algorithmic implementations, including reinforcement learning (RL)-based strategies. These RL-based frameworks, as well as extrapolative machine learning, can also be used to enhance the overall uniqueness and novelty of the generated structures, including generating truly out-of-distribution materials or sampling binding energies unseen in the training set \cite{park_guiding_2026}.

\section{Methods}

\subsection{Representation of adsorbate--catalyst systems}
GACE learns a single joint flow that transports a noisy sample to an adsorbate--catalyst system. Following a factorized representation \cite{kim_catflow_2026, kim_atommof_2026}, each system, $\mathcal{S}$, is described by the adsorbate, $\mathcal{S}_\text{ads}$, the catalyst bulk cell, $\mathcal{S}_\text{bulk}$, and the scaling matrix, $\bm{M}$, which scales the bulk cell to the full surface. The adsorbate system of $N_\text{ads}$ atoms is described as $\mathcal{S}_\text{ads} = (\bm{z}_\text{ads},\bm{x}_\text{ads}^\text{gas}, \bm{x}_{\text{ads}})$, where $\bm{x}_\text{ads}^\text{gas}$ is the reference gas phase positions and $\bm{x}_{\text{ads}}$ is the adsorbate positions on the surface. The adsorbate atom types, $\bm{z}_\text{ads} \in \{1,6,7,8\}^{N_\text{ads}}$, are constrained to hydrogen, carbon, oxygen, and nitrogen atoms, and during the training, the gas-phase reference geometry is translated to its center of mass and randomly rotated by $\bm{R} \in SO(3)$ so the model learns invariance to the reference orientation. Thus, at the target binding energy $E_\text{bind}$, we are interested in solving $\bm{x}_\text{ads} \in \mathbb{R}^{N_\text{ads}\times 3}$, the relaxed Cartesian positions of the adsorbate atoms in the supercell frame of the bulk cell system (i.e., the surface), described below. 

For a bulk cell system of $N_\text{bulk}$ atoms, $\mathcal{S}_\text{bulk}=(\bm{z}_\text{bulk},\bm{f}_\text{bulk},\bm{L}_\text{bulk})$, where $\bm{z}_\text{bulk} \in \{1,\dots,100\}^{N_\text{bulk}}$ denotes crystal bulk atom types, 
$\bm{f}_\text{bulk}\in [0,1)^{N_\text{bulk}\times 3}$ denotes fractional coordinates,
and $\bm{L}_\text{bulk} \in \mathbb{R}^{3 \times 3}$ denotes the full lattice matrix of the bulk cell, decomposed into lattice lengths
$\bm{l} \in \mathbb{R}^3$ and the lattice angles  $\bm{\alpha} \in \mathbb{R}^3$. 
The scaling matrix is represented by an integer matrix, $\bm{M} \in \mathbb{Z}^{3\times 3}$, where the full catalyst lattice (i.e., the supercell) is recovered through $\bm{L}_\text{catalyst} = \bm{M} \bm{L}_\text{bulk}$. This representation (1) simplifies the training task by reducing the system atom count by an average of 76\% (see Supplementary Figure 1) and (2) provides a natural rotationally invariant representation.  Thus, at $E_\text{bind}$, we are interested in solving for the unrelaxed catalyst surface, $\mathcal{S}_\text{cat}=(\mathcal{S}_\text{bulk}, \bm{M})$, where the overall model objective is to learn the conditional probability distribution, $p(\bm{z}_\text{bulk},\bm{f}_\text{bulk},\bm{l}, \bm{\alpha}, \bm{M}, \bm{x}_\text{ads} \mid \bm{z}_{\text{ads}}, \bm{x}_\text{ads}^\text{gas}, E_\text{bind})$. 
\medskip 

\noindent \textbf{Training and validation datasets.} GACE is trained on approximately 460k adsorbate--catalyst systems from the Open Catalyst 2020 (OC20) dataset \cite{chanussot_open_2021}. However, each system is represented with its factorized representation previously developed for the OC20 dataset \cite{kim_catflow_2026}, where every entry contains the bulk cell, taken from the unrelaxed (initial) OC20 slab, the integer scaling matrix, the adsorbate atom types and Cartesian positions, the gas-phase geometry of the molecule, and the DFT-predicted binding energy \cite{chanussot_open_2021}. Lattice lengths and angles are computed from the bulk cell vectors, and bulk cell Cartesian positions are converted to fractional coordinates. The in-distribution (ID) validation set, which contains 24k adsorbate--catalyst systems, is used for hyperparameter tuning. The out-of-distribution (OOD) validation set, which is used for evaluation on unseen adsorbates, contains 7 different adsorbates across 24k adsorbate--catalyst configurations. Refer to Supplementary Note 1 for more information on the factorized representation. 

\subsection{Conditional flow matching over adsorbate--catalyst systems}
GACE extends ZATOM-1~\cite{morehead_zatom-1_2026}, a flow matching model designed for molecules and bulk crystals, to adsorbate--catalyst systems. Using an endpoint parameterization of conditional flow matching, GACE learns transport from modality-specific priors to approximate the joint conditional data distribution $p(\bm{z}_\text{bulk},\bm{f}_\text{bulk},\bm{l}, \bm{\alpha}, \bm{M}, \bm{x}_\text{ads} \mid \bm{z}_{\text{ads}}, \bm{x}_\text{ads}^\text{gas}, E_\text{bind})$. 
 
\medskip
\noindent \textbf{Priors and interpolants.}
We represent each configuration by continuous structural quantities $\bm{X}=(\bm{f}_{\text{bulk}},\bm{l},\bm{\alpha},\bm{M}, \bm{x}_{\text{ads}})$ and discrete bulk cell atom types $\bm{z}_{\text{bulk}}$.  Among the continuous quantities, the supercell transformation matrix $\bm{M}$ uses a near-identity prior,
$\bm{M}_0=\bm{I}+0.1\bm{\epsilon}$, with $\bm{\epsilon}\sim\mathcal{N}(\bm{0}, \bm I)$, whereas the rest are initialized independently from standard Gaussian priors. We then construct an intermediate state by linearly interpolating between its prior sample and data endpoint,
\begin{equation}
    \bm{X}_t=(1-t)\bm{X}_0+t\bm{X}_1.
    \label{eq:cont_interp}
\end{equation}
A single time $t$ is shared across all quantities in a configuration. 
During training, we sample $t\sim\mathrm{Beta}(1.8,1)$ to emphasize states closer to the data endpoint.

Bulk cell atom types $\bm{z}_{\text{bulk}}$ follow a discrete probability path from an all-masked prior to their observed identities \cite{gat_discrete_2024}.
Each atom independently takes its endpoint identity with probability $t$ and remains masked with probability $1-t$,
\begin{equation}
    p_t(z_{t,i}\mid z_{1,i})
    = t\,\mathds{1}\{z_{t,i}=z_{1,i}\}
    + (1-t)\,\mathds{1}\{z_{t,i}=\mathcal{M}\},
    \qquad i=1,\ldots,N_{\text{bulk}},
    \label{eq:markov_chain}
\end{equation}
where $z_{t,i}$ is the type of bulk cell atom $i$ in $\bm{z}_{\text{bulk},t}$ (we drop the bulk subscript for brevity) and $\mathcal{M}$ denotes the mask token. Together, these continuous and discrete states define the model interpolant input $\mathcal{ I}_t=(\bm{z}_{\text{bulk},t},\bm{f}_{\text{bulk},t},\bm{l}_t, \bm{\alpha}_t, \bm{M}_t, \bm{x}_{\text{ads},t})$.

\medskip
\noindent \textbf{Model architecture.} At each flow time $t$, the endpoint predictor $F_\theta$ uses a shared transformer encoder and output-specific decoders on a joint embedded sequence $\bm{h}_{\text{in}}$ constructed from input $(\mathcal{I}_t, t, c)$, where $c =(\bm{z}_{\text{ads}},\bm{x}_{\text{ads}}^{\text{gas}},E_{\text{bind}})$. Specifically, $\bm{h}_{\text{in}}$ is formed by appending the adsorbate block $\bm{h}_{\text{in,ads}} \in \mathbb R^{\tilde{N}_{\text{ads}}\times d}$ to the bulk cell block $\bm{h}_{\text{in,bulk}}\in \mathbb R^{\tilde{N}_{\text{bulk}}\times d}$, where each block is padded separately to the batch maximum length $\tilde{N}_{\text{bulk}}$ and $\tilde{N}_{\text{ads}}$, respectively. The $i$-th bulk cell token (atom), $i=1,...,N_{\text{bulk}}$, combines embeddings of atom-wise information ($\bm{f}_{\text{bulk},t,i}$ and $z_{\text{bulk},t,i}$) with supercell lattice embeddings ($\bm{l}_t, \bm{\alpha}_t, \bm{M}_t$) shared across the bulk cell block. 
The $j$-th adsorbate token, $j=1,...,N_{\text{ads}}$, combines embeddings of its current positions and atom types $(\bm{x}_{\text{ads},t,j}, z_{\text{ads},t,j})$, as well as the gas-phase reference coordinates $\bm{x}_{\text{ads},j}^{\text{gas}}$. Both token groups also receive positional and component-type embeddings, together with the shared conditioning Fourier time encoding and a linear binding energy embedding. The transformer encoder applies bidirectional self-attention across all non-padding tokens in $\bm{h}_{\text{in}}$, allowing catalyst and adsorbate embeddings to attend to one another throughout the encoder.

The encoder output $\bm{h}_{\text{out}}$ is then split into bulk cell and adsorbate representations, $\bm{h}_{\text{out,bulk}}$ and $\bm{h}_{\text{out,ads}}$, and passed into individual decoders to decode bulk crystal quantities $(\bm z_{\text{bulk}}, \bm f_{\text{bulk}}, \bm{l},\bm{\alpha}, \bm{M})$, and adsorbate coordinates $(\bm x_{\text{ads}})$. 
Each decoder first applies self-attention within its group, then cross-attends to the joint input $\bm{h}_{\text{in}}$ before a SwiGLU feed-forward layer and a prediction head.
Compared with ZATOM-1's full-sequence decoding \cite{morehead_zatom-1_2026}, this design specializes each decoder's updates to its target component (i.e., either adsorbate or catalyst) and reduces attention computation. To this end, $F_\theta$ outputs the predicted clean bulk cell quantities $(\hat{\bm{z}}_{\text{bulk}}, \hat{\bm{f}}_{\text{bulk}}, \hat{\bm{l}}, \hat{\bm{\alpha}},\hat{\bm{M}})$, and adsorbate coordinates $\hat{\bm{x}}_{\text{ads}}$. Model hyperparameters are summarized in Supplementary Table 1.

\medskip
\noindent \textbf{Training objective.} The training loss is the sum of weighted $\mathcal L_1$ loss for continuous quantities, 
\begin{equation}
    \mathcal{L}_{\text{cont}}
    =\lambda_\text{frac}\mathcal{L}_{\bm{f}_{\text{bulk}}}
    +\lambda_{\text{ads}}\mathcal{L}_{\bm{x}_{\text{ads}}}+\lambda_{\text{lat}}
      \bigl(\mathcal{L}_{\bm{l}}+\mathcal{L}_{\bm{\alpha}}\bigr)
    +\lambda_M\mathcal{L}_{\bm{M}} 
\label{eq:cont_loss}
\end{equation}
and a weighted cross-entropy loss over the currently masked atoms
\begin{equation}
    \mathcal{L}_{\text{disc} }
    =-\frac{\lambda_z}{\max(1,\sum_i\mathds{1}\{z_{t,i}=\mathcal{M}\})}
    \sum_{i}\mathds{1}\{z_{t,i}=\mathcal{M}\}\,
    \log p_\theta(z_{1,i}\mid\mathcal{I}_t,t,c).
    \label{eq:disc_loss}
\end{equation} 

We minimize the time-weighted objective
\begin{equation}
    \mathcal{L}
    =
        w(t)\bigl(
        \mathcal{L}_{\text{cont}}+
        \mathcal{L}_{\text{disc}}
        \bigr),
    \qquad
    w(t)=\min\!\left(\frac{1}{1-t},50\right)
    \label{eq:time_loss}
\end{equation}
where time weighting $w(t)$ increases the contribution of endpoint errors near $t=1$. The full training algorithm is detailed in Supplementary Algorithm 1.

\medskip
\noindent \textbf{Sampling algorithm.}
For a specified bulk cell atom count and conditioning information $c$, we initialize each generated quantity from its corresponding prior. At each time step $t$, the model predicts the clean endpoints from the current configuration.  For continuous quantities, these predictions define the velocity used in the Euler update,
\begin{equation}
    \bm{X}_{t+\Delta t}
    =\bm{X}_t+
    \Delta t\,\frac{\hat{\bm{X}}_1-\bm{X}_t}{1-t}.
    \label{eq:euler_step}
\end{equation}

Bulk cell atom types evolve through a continuous-time Markov chain \cite{gat_discrete_2024}. 
Each masked atom is selected for unmasking, where its identity is sampled from the predicted categorical distribution,
\begin{equation}
    z_{t+\Delta t,i}=
    \begin{cases}
        \hat{z}_{1,i},
        & \text{with probability } q_{t,i},\\
        z_{t,i}, & \text{with probability } 1-q_{t,i},
    \end{cases}
    \qquad
    \hat{z}_{1,i}\sim
    p_\theta(\,\cdot\mid\mathcal{I}_t,t,c),
    \label{eq:ctmc_step}
\end{equation}
where $q_{t,i} = \mathds{1}\{z_{t,i}=\mathcal{M}\} \min\!\left\{\frac{\Delta t}{1-t},\,1\right\}$. Already revealed atom types remain fixed. The full sampling procedure is summarized in Supplementary Algorithm 2.

\medskip 

\subsection {Post-generation processing}
\textbf{Slab assembly.} We assemble the generated factorized modalities ($\bm{f}_\text{bulk}, \bm{z}_\text{bulk}, \bm{l}, \bm{\alpha}, \bm{M}$) into a surface by (1) building the bulk lattice, (2) expanding it into the full supercell, and (3) adding vacuum to create the full surface. First, the generated lattice lengths $\bm{l} = (l_a, l_b, l_c)$ and angles $\bm{\alpha} = (\alpha, \beta, \gamma)$ are converted into $\bm{L}_\text{bulk}$, whose rows are the cell vectors $\bm{a}$, $\bm{b}$, and $\bm{c}$. The lattice matrix is constructed following \texttt{pymatgen}'s convention \cite{ong_python_2013}, which places $\bm{c}$ along the Cartesian $z$-axis and $\bm{a}$ in the $xz$-plane. This representation is shown in eq. (\ref{eq:lattice_matrix}), where $\gamma^*$ is the corresponding reciprocal-lattice angle. The full bulk cell is created by filling the lattice with the generated atom positions and identities. 

\begin{equation}
    \bm{L}_\text{bulk} =
    \begin{bmatrix} \bm{a} \\ \bm{b} \\ \bm{c} \end{bmatrix}
    =
    \begin{bmatrix}
        l_a\sin\beta & 0 & l_a\cos\beta \\
        -l_b\sin\alpha\cos\gamma^* & l_b\sin\alpha\sin\gamma^* & l_b\cos\alpha \\
        0 & 0 & l_c
    \end{bmatrix}, \ \cos\gamma^* = \frac{\cos\alpha\cos\beta - \cos\gamma}{\sin\alpha\sin\beta}
    \label{eq:lattice_matrix}
\end{equation}

With the full bulk cell, $\bm{L}_\text{catalyst} = (\bm{a}', \bm{b}', \bm{c}')^{\top}$ is derived via $\bm{L}_\text{catalyst} = \bm{M} \bm{L}_\text{bulk}$, where the rows $\bm{a}'$, $\bm{b}'$, and $\bm{c}'$ are the supercell lattice vectors and the bulk atoms are copied to every lattice translation inside the new cell. Lastly, 30~\AA\ of vacuum is added by stretching the third supercell vector $\bm{c}'$, as shown in eq. (\ref{eq:vac_scale}). Altogether, this build process results in the full catalyst surface, where samples that cannot be assembled are discarded from the generated set. 

\begin{equation}
    \bm{c}'_\text{vac} = \bm{c}' \, \frac{\lVert \bm{c}' \rVert + 30~\text{\AA}}{\lVert \bm{c}' \rVert}.
    \label{eq:vac_scale}
\end{equation}

\medskip 

\noindent \textbf{Validity.} Each generated structure is subject to validity checks to ensure all adsorbate--catalyst configurations are physically plausible. A structure is considered valid only if (1) the cell volume is at least 0.10~\AA$^3$, (2) every pair of catalyst atoms $i, j$ satisfies $d_{ij} \geq \lambda (r_i + r_j)$, where $r_i$ and $r_j$ are covalent radii and $\lambda = 0.75$, (3) every pair of adsorbate atoms and catalyst--adsorbate atom pair are separated by at least 0.5~\AA, and (4) the catalyst contains at least one element with atomic number between 22 and 83 (Ti to Bi), corresponding to the metal range of OC20. While the majority of these are standard validity checks for generative models \cite{negishi_continuous_2026, zeni_generative_2025}, the proposed catalyst interatomic distance check is an intentional deviation from the traditional $d_{ij} > 0.5$~\AA. We found that accounting for the atomic radii with a scaling factor fitted from OC20 catalyst structures, such that 99\% of OC20 catalysts pass, is a better assessment of structural validity that discards implausible atomic overlap. In fact, the majority of invalid candidates, especially for larger systems, can be attributed to this criterion. Notably, we did not apply the same criterion to adsorbate--adsorbate or adsorbate--catalyst interatomic distances. Unlike the catalyst, we let the subsequent relaxation correct any problematic adsorbate atoms. 

\medskip 

\noindent \textbf{Uniqueness and Novelty.} Uniqueness is defined as the number of distinct catalyst surfaces within a generated set divided by the total number of surfaces. For all generated (unrelaxed) surfaces, adsorbate atoms are removed, and the remaining surfaces are grouped and assessed for uniqueness using \texttt{pymatgen}'s \texttt{StructureMatcher} with tolerances \texttt{ltol}=0.2, \texttt{stol}=0.3, and \texttt{angle\_tol}=5.0, following previous work \cite{zeni_generative_2025, ong_python_2013}. However, because the top and bottom faces of a surface can expose different facets, we extended this method into an orientation-aware variant for assessing surface uniqueness. We refer to this as the surface matching algorithm throughout the main text. For more information on this adaptation, refer to Supplementary Note 3. Compositional uniqueness is defined as the fraction of generated surfaces with a distinct composition within each adsorbate class. Two surfaces share a composition if their fractional elemental compositions differ by less than 0.05 for every element.

In the inverse design pipeline, deduplication was instead performed on the full adsorbate--catalyst configuration, so that identical catalysts with distinct adsorbate placements are retained as unique candidates. Instead of grouping all generated structures, this algorithm iterates through each generated structure and compares it to the collated list of previously generated unique structures using \texttt{pymatgen}'s \texttt{StructureMatcher} with tolerances \texttt{ltol}=0.2, \texttt{stol}=0.3, and \texttt{angle\_tol}=5.0 \cite{ong_python_2013}. Depending on whether the adsorbate--catalyst configuration is matched to one currently in the list, it is either appended to the list of unique structures or discarded from the set before assessing the next generated structure. In this case, we do not need to apply the surface matching algorithm, as the adsorbate on the surface automatically breaks the rotational/reflection invariance. 

Novelty is defined as the fraction of generated catalyst surfaces that are distinct from all OC20 surfaces paired with the same adsorbate. To build this reference set, we collected every surface paired with that adsorbate from both the OC20 training and validation sets. This tests whether the model simply reproduces adsorbate--surface pairs seen during training and ensures that a novel surface could not have been found by a forward screen of the OC20 dataset. For a broader assessment of novelty, we also compare the generated surfaces to all surfaces in the OC20 training set. During these analyses, the generated and OC20 sets of structures, both unrelaxed, were collected and canonicalized so that the adsorbate was removed and the surface was centered with 20~\AA\ of vacuum. We assessed catalyst novelty using the same surface matching algorithm used for structural uniqueness. Lastly, compositional novelty is defined as the fraction of generated surfaces whose composition does not match any surface in the OC20 reference set. As before, two compositions match if their fractional elemental compositions differ by less than 0.05 for every element.

\medskip 

\noindent \textbf{MLIP and DFT optimizations.} Adsorbate binding energies were calculated with the Universal Model for Atoms (UMA) using the uma-s-1p1 checkpoint and its OC20 task head \cite{wood_uma_2025}. Both the adsorbate--surface system and the clean surface were relaxed with the L-BFGS optimizer until the maximum force fell below 0.05~eV/\AA, up to a limit of 200 steps. Catalyst atoms within 2~\AA\ of the topmost atom along $\bm{c}'$ were treated as surface atoms and relaxed with the adsorbate, while all deeper catalyst atoms were held fixed. Only structures where both relaxations converged were retained. The binding energy of an adsorbate $A$ is then calculated as

\begin{equation}
    E_\text{bind} = E_{\text{A*}} - E_{\text{surface}} - \sum_{i \in A} E_{i}^{\text{ref}},
\end{equation}

where $E_{\text{A*}}$ is the energy of the relaxed adsorbate--surface system, $E_{\text{surface}}$ is the energy of the relaxed clean surface, and $E_{i}^{\text{ref}}$ is the gas-phase reference energy of each atom in the adsorbate. Following the OC20 reference scheme, the atomic references for H, C, N, and O are derived from H$_2$, CO, N$_2$, and H$_2$O gas-phase molecules \cite{chanussot_open_2021}.

Bulk and surface energies were computed with the EquiformerV2-153M-OMat24-MP-sAlex checkpoint, which predicts both energies above the convex hull and surface energies accurately \cite{barroso-luque_open_2024, mehdizadeh_surface_2025}. In each case, the atomic positions of the bulk cell were first relaxed until the maximum force fell below 0.05~eV/\AA. Energies above the hull were evaluated against Materials Project reference phases \cite{jain_commentary_2013}. For surface energies, the clean surface was rebuilt from the relaxed bulk cell and $\bm{M}$, and relaxed with the subsurface atoms fixed. The surface energy is calculated as

\begin{equation}
    \gamma_s = \frac{E_{\text{surface}} - n E_{\text{bulk}}}{2\mathcal{A}},
\end{equation}

where $E_{\text{bulk}}$ is the energy of the relaxed bulk cell, $n = |\det \bm{M}|$ is the number of bulk cells in the surface, and $\mathcal{A} = |\bm{a}' \times \bm{b}'|$ is the surface area. Because the top and bottom terminations of a generated surface may differ and only the top face is relaxed, $\gamma_s$ represents an upper bound on the average surface energy of the two terminations rather than the surface energy of the exposed face alone. For both quantities, we set the metastability limit based on existing synthesizability criteria  \cite{jiang_predictive_2025, tolborg_free_2022} and take the 95\% confidence interval of EquiformerV2 predictions from errors reported in previous studies \cite{barroso-luque_open_2024, mehdizadeh_surface_2025}.

All DFT adsorption energy calculations were completed using the Vienna Ab Initio Simulation Package (VASP) with the revised Perdew--Burke--Ernzerhof (RPBE) functional \cite{hammer_improved_1999, kresse_ab_1993, kresse_efficiency_1996, kresse_efficient_1996}. A plane-wave energy cutoff of 350~eV was used for valence electron expansion, while the core electrons were accounted for using the projector augmented-wave (PAW) potentials. The Brillouin zone was sampled with a $k_x \times k_y \times 1$ Monkhorst--Pack $k$-point grid following the OC20 scheme \cite{chanussot_open_2021}, where $k_x$ and $k_y$ are 40~\AA\ divided by the largest Cartesian component of the $\bm{a}'$ and $\bm{b}'$ lattice vectors, respectively. Periodic images in the $z$-direction were separated by a vacuum layer of 30~\AA{} to minimize interactions. All adsorbates and the two topmost slab layers were relaxed by geometry optimization, with forces converged to $< 0.03~\text{eV/\AA}$. Adsorption energies were computed with the same reference scheme used in OC20. 

\section{Data availability}
All generated and relaxed adsorbate--catalyst structures, DFT calculations, and associated energy data supporting this study are available on Zenodo at \url{https://doi.org/10.5281/zenodo.25306620}.

\section{Code availability}
The GACE implementation is available at
\url{https://github.com/DeanMSweeney/gace}. 

\section{Acknowledgements}
The authors would like to thank the National Science Foundation for providing funding support for this research via the CAREER Award 2236138. 

\section{Author contributions}
D.M.S. wrote the initial manuscript draft, performed all computational studies, and was responsible for data collection and analysis. W.Y., Y.W., and V.M. advised D.M.S. on computational studies and reviewed/edited the manuscript. B.R.G. reviewed/edited the manuscript, advised D.M.S. on all computational studies, and conceived the original work.

\section{Competing interests}
The authors declare no competing interests.

\bibliographystyle{unsrtnat}
\bibliography{references}

\end{document}


\maketitle
\tableofcontents
\clearpage

\suppnote{Factorized representation of adsorbate--catalyst systems}
\label{note:factorized}

GACE uses a factorized representation of adsorbate--catalyst 
systems \cite{kim_catflow_2026, kim_atommof_2026}. Each system, $\mathcal{S}$, is described by the adsorbate, $\mathcal{S}_\text{ads}$, the catalyst bulk cell, $\mathcal{S}_\text{bulk}$, and the scaling matrix, $\bm{M}$, which scales the bulk cell to the full surface. Because OC20 surfaces originated from Materials Project bulk crystals \cite{jain_commentary_2013}, the bulk cell can be extracted from each unrelaxed surface by removing the vacuum layer, finding the smallest repeating cell with \texttt{pymatgen} \cite{ong_python_2013}, and solving $\bm{L}_\text{catalyst} = \bm{M}\bm{L}_\text{bulk}$ for $\bm{M}$. Each surface was then rebuilt from this representation, and only samples whose rebuilt surface matches the original OC20 structure are retained in the factorized dataset (99\% of surfaces). The adsorbate is described by its relaxed positions on the surface and a gas-phase reference geometry. We employed this factorized representation for both model training using OC20's training set and hyperparameter tuning using OC20's in-distribution (ID) validation set. Instead of generating all surface atoms directly, this approach (1) greatly reduces the system size and (2) matches the input format of models pretrained on bulk crystals, allowing GACE to be initialized from ZATOM-1's pretrained weights \cite{morehead_zatom-1_2026}.  For additional details on the dataset, see Kim et al. \cite{kim_catflow_2026, kim_atommof_2026}. 

\begin{figure}[h]
  \centering
  \includegraphics[width=0.75\linewidth]{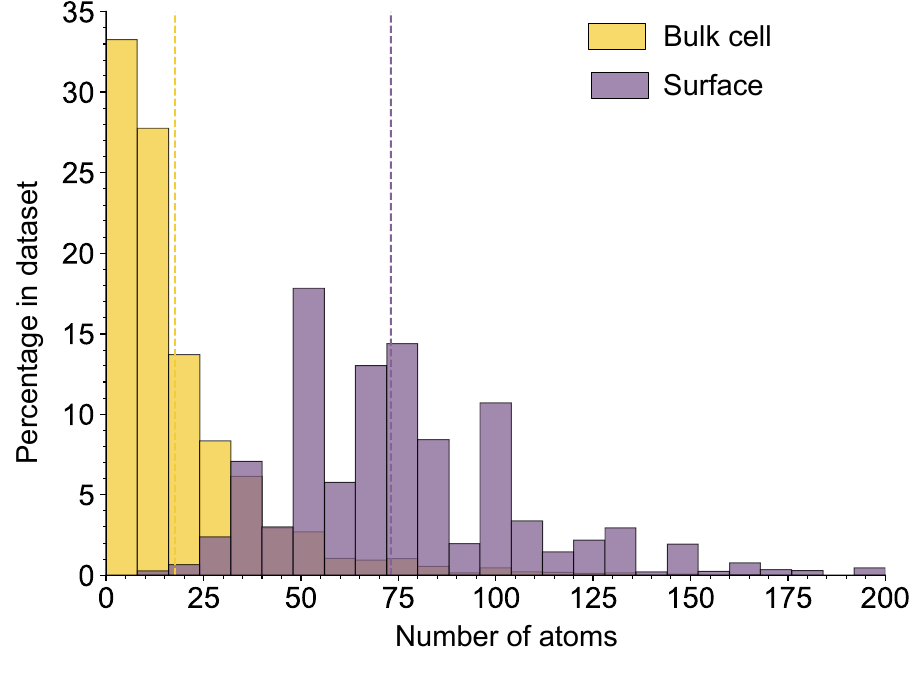}
  \caption{Number of atoms in the bulk cell versus the full surface across the OC20 training set. Dashed lines mark the means (bulk cell, 17.6 atoms; surface, 73.1 atoms).}
  \label{fig:natoms}
\end{figure}

Supplementary Figure~\ref{fig:natoms} compares the number of atoms in each OC20 surface in the training set with the number in its bulk cell. The mean bulk cell contains 17.6 atoms, which is a 76\% reduction in system size compared to the full surface representation (73.1). This empirical bulk cell size distribution is used to draw $\Nbulk$ for variable cell sizes.

\clearpage
\suppnote{Training and sampling details}
\label{note:training}

\textbf{Hyperparameters.} Supplementary Table~\ref{tbl:hparams} lists the model architecture and hyperparameters of GACE. All runs were trained on the factorized OC20 training set, where the ID validation set was used for hyperparameter tuning. The full 200 epochs took approximately 142 GPU-hours.  Shared weights were initialized from the pretrained ZATOM-1 checkpoint \cite{morehead_zatom-1_2026}.
\begin{table}[h]
  \centering
  \caption{Training and sampling hyperparameters.}
  \label{tbl:hparams}
  \small
  \begin{tabular}{@{}llr@{}}
    \toprule
    Group & Hyperparameter & Value \\
    \midrule
    \multicolumn{3}{@{}l}{\textbf{Training}} \\
    \midrule
    \multirow{4}{*}{Architecture}
      & Hidden dimension & 768 \\
      & Encoder layers & 16 \\
      & Attention heads & 8 \\
      & Decoder blocks (one per output modality) & 6 \\
      & Parameters & 170~M \\
    \midrule
    \multirow{5}{*}{Flow matching}
      & Interpolant & Linear \\
      & Time distribution & $t \sim \mathrm{Beta}(1.8, 1)$ \\
      & Continuous prior ($\bm{f}_\text{bulk}, \bm{l}, \bm{\alpha}, \bm{x}_\text{ads}$) & $\mathcal{N}(\bm{0}, \bm{I})$ \\
      & Scaling-matrix prior & $\bm{M}_0 = \bm{I} + 0.1\,\bm{\epsilon},\ \bm{\epsilon} \sim \mathcal{N}(\bm{0},\bm{I})$ \\
      & Atom-type prior & Masked \\
    \midrule
    \multirow{7}{*}{Loss}
      & Continuous loss & L1 \\
      & Discrete loss & Cross-entropy (masked atoms) \\
      & $\lambda_\text{frac}$ (fractional coordinates) & 2.5 \\
      & $\lambda_z$ (atom types) & 0.1 \\
      & $\lambda_\text{lat}$ (lengths and angles) & 1.0 \\
      & $\lambda_M$ (scaling matrix) & 1.0 \\
      & $\lambda_\text{ads}$ (adsorbate positions) & 1.0 \\
    \midrule
    \multirow{6}{*}{Optimization}
      & Optimizer & AdamW \\
      & Peak learning rate & $5\times10^{-4}$ \\
      & $(\beta_1, \beta_2)$, $\epsilon$ & (0.9, 0.99), $10^{-8}$ \\
      & Weight decay & 0 \\
      & LR schedule & Linear warmup (5\%) + cosine decay to 0 \\
      & EMA decay & 0.9999 \\
    \midrule
    \multirow{4}{*}{Batching and hardware}
      & Batch size per GPU & 128 \\
      & Gradient accumulation & 2 \\
      & GPUs & 2 $\times$ NVIDIA GH200 \\
      & Precision & bf16 mixed \\
    \midrule
    \multicolumn{3}{@{}l}{\textbf{Sampling}} \\
    \midrule
    \multirow{5}{*}{Generation}
      & Time grid & 100 points on $[0, 1]$ \\
      & Continuous integrator & Euler \\
      & Atom-type update & CTMC unmasking \\
      & Precision & fp32 \\
      & Batch size & 1000 \\
    \bottomrule
  \end{tabular}
\end{table}

\clearpage 

\noindent \textbf{Training algorithm for GACE.} Algorithm~\ref{alg:train} summarizes the training procedure for GACE. Layers shared with ZATOM-1 \cite{morehead_zatom-1_2026} are initialized from its pretrained weights, while layers specific to GACE are randomly initialized from a normal distribution. All parameters are then trained jointly, with none frozen. Within each training step, all quantities of a structure share a single time $t$.

\begin{algorithm}[h]
  \caption{GACE training}
  \label{alg:train}
  \begin{algorithmic}[1]
    \Require Training set $\mathcal{D}$; model $F_\theta$
    \Repeat
      \State Sample a minibatch of $(\mathcal{S}, c)$ from $\mathcal{D}$, with $c = (\bm{z}_\text{ads}, \bm{x}_\text{ads}^\text{gas}, E_\text{bind})$
      \For{each structure in the minibatch}
        \State $t \sim \mathrm{Beta}(1.8, 1)$
        \State $\bm{X}_1 \gets (\bm{f}_\text{bulk}, \bm{l}, \bm{\alpha}, \bm{M}, \bm{x}_\text{ads})$
        \State $\bm{f}_{\text{bulk},0}, \bm{l}_0, \bm{\alpha}_0, \bm{x}_{\text{ads},0} \sim \mathcal{N}(\bm{0}, \bm{I})$; \quad $\bm{M}_0 \gets \bm{I} + 0.1\,\bm{\epsilon}$, \quad $\bm{\epsilon} \sim \mathcal{N}(\bm{0}, \bm{I})$
        \State $\bm{X}_t \gets (1 - t)\,\bm{X}_0 + t\,\bm{X}_1$
        \For{$i = 1, \dots, N_\text{bulk}$}
          \State $z_{\text{bulk},t,i} \gets z_{\text{bulk},1,i}$ with probability $t$, otherwise $\mathcal{M}$
        \EndFor
        \State $\mathcal{I}_t \gets (\bm{z}_{\text{bulk},t}, \bm{X}_t)$
      \EndFor
      \State $(\hat{\bm{z}}_\text{bulk}, \hat{\bm{f}}_\text{bulk}, \hat{\bm{l}}, \hat{\bm{\alpha}}, \hat{\bm{M}}, \hat{\bm{x}}_\text{ads}) \gets F_\theta(\mathcal{I}_t, t, c)$
      \State $\mathcal{L} \gets w(t)\,(\mathcal{L}_\text{cont} + \mathcal{L}_\text{disc})$
      \State Update $\theta$ with AdamW on $\nabla_\theta \mathcal{L}$ 
    \Until{max epochs reached}
    \State \Return Model weights at the epoch with the lowest ID validation loss
  \end{algorithmic}
\end{algorithm}

\clearpage

\noindent \textbf{Sampling algorithm for GACE.} Algorithm~\ref{alg:sample} summarizes the sampling procedure used to generate adsorbate--catalyst configurations, starting from a target binding energy, adsorbate, and bulk cell size. Continuous quantities follow Euler steps on the velocity implied by the predicted endpoint, and atom types follow the continuous-time Markov chain (CTMC) unmasking rule, where every remaining masked atom type is unmasked at $t=1$.

\begin{algorithm}[h]
  \caption{GACE sampling}
  \label{alg:sample}
  \begin{algorithmic}[1]
    \Require Conditioning $c = (\bm{z}_\text{ads}, \bm{x}_\text{ads}^\text{gas}, E_\text{bind})$; bulk cell size $N_\text{bulk}$; time grid $0 = t_0 < \dots < t_K = 1$; trained model $F_\theta$
    \State $\bm{f}_\text{bulk}, \bm{l}, \bm{\alpha}, \bm{x}_\text{ads} \sim \mathcal{N}(\bm{0}, \bm{I})$; \quad $\bm{M} \gets \bm{I} + 0.1\,\bm{\epsilon}$, \quad $\bm{\epsilon} \sim \mathcal{N}(\bm{0}, \bm{I})$
    \State $z_{\text{bulk},i} \gets \mathcal{M}$ for $i = 1, \dots, N_\text{bulk}$
    \For{$k = 0, \dots, K - 1$}
      \State $t \gets t_k$; \quad $\Delta t \gets t_{k+1} - t_k$
      \State $\mathcal{I}_t \gets (\bm{z}_\text{bulk}, \bm{f}_\text{bulk}, \bm{l}, \bm{\alpha}, \bm{M}, \bm{x}_\text{ads})$
      \State $(\hat{\bm{z}}_\text{bulk}, \hat{\bm{f}}_\text{bulk}, \hat{\bm{l}}, \hat{\bm{\alpha}}, \hat{\bm{M}}, \hat{\bm{x}}_\text{ads}) \gets F_\theta(\mathcal{I}_t, t, c)$
      \For{$\bm{X} \in \{\bm{f}_\text{bulk}, \bm{l}, \bm{\alpha}, \bm{M}, \bm{x}_\text{ads}\}$}
        \State $\bm{X} \gets \bm{X} + \Delta t\, \dfrac{\hat{\bm{X}}_1 - \bm{X}}{1 - t}$
      \EndFor
      \For{$i = 1, \dots, N_\text{bulk}$}
        \State $q_{t,i} \gets \mathds{1}\{z_{\text{bulk},t,i} = \mathcal{M}\}\,\min\!\big(\tfrac{\Delta t}{1 - t}, 1\big)$
        \State With probability $q_{t,i}$: $z_{\text{bulk},t,i} \gets \hat{z}_{\text{bulk},i}$
      \EndFor
    \EndFor
    \State $\bm{M} \gets \mathrm{round}(\bm{M})$
    \State \Return $(\bm{z}_\text{bulk}, \bm{f}_\text{bulk}, \bm{l}, \bm{\alpha}, \bm{M}, \bm{x}_\text{ads})$
  \end{algorithmic}
\end{algorithm}

\clearpage
\suppnote{Orientation-aware surface matching}
\label{note:matcher}

The structure matching algorithm in \texttt{pymatgen} (i.e., \texttt{StructureMatcher()}) was developed mainly for bulk crystals by identifying any operation in $O(3)$ that makes two structures degenerate. For surfaces, this includes a 180$^\circ$ rotation about an in-plane axis or mirror images. Because the top and bottom of a surface can produce genuinely distinct facets and thus reaction chemistry, we modified the matcher to only allow transformations that keep the active face on top. Each surface is first canonicalized by rotating its surface normal, $\hat{\bm{n}} = \sigma \frac{\bm{a}' \times \bm{b}'}{\lVert \bm{a}' \times \bm{b}' \rVert}$, so that it points along $+z$, where $\bm{a}'$ and $\bm{b}'$ are the in-plane surface lattice vectors and $\sigma = \pm 1$ is chosen so that $\hat{\bm{n}}$ points toward the top atoms (i.e., $\bm{R}\hat{\bm{n}} = \hat{\bm{z}}$). For each candidate alignment proposed by the matcher, we compute the transformation $\bm{T}$ relating the candidate and target cells and accept it only if $T_{zz} = \hat{\bm{z}}^\top \bm{T} \hat{\bm{z}} > 0$, which excludes operations that flip the surface. This orientation-aware adaptation, which we refer to as the surface matching algorithm (i.e., \texttt{SurfaceMatcher()}) throughout the main text,  is detailed in Algorithm~\ref{alg:matcher}. 

\begin{algorithm}[h]
  \caption{Orientation-aware surface matching}
  \label{alg:matcher}
  \begin{algorithmic}[1]
    \Require Surfaces $A$, $B$ (adsorbate removed); tolerances \texttt{ltol}=0.2, \texttt{stol}=0.3, \texttt{angle\_tol}=5.0
    \For{$S \in \{A, B\}$}
      \State $\hat{\bm{n}} \gets \sigma\, \frac{\bm{a}' \times \bm{b}'}{\lVert \bm{a}' \times \bm{b}' \rVert}$, with $\sigma = \pm 1$ chosen so $\hat{\bm{n}}$ points toward the top atoms
      \State Rotate $S$ by $\bm{R}$ such that $\bm{R}\hat{\bm{n}} = \hat{\bm{z}}$
    \EndFor
    \For{each candidate alignment proposed by \texttt{StructureMatcher}$(A, B)$}
      \State $\bm{T} \gets$ transformation relating the cells of $A$ and $B$
      \If{$\hat{\bm{z}}^\top \bm{T} \hat{\bm{z}} > 0$ and the alignment is within tolerance}
        \State \Return match
      \EndIf
    \EndFor
    \State \Return no match
  \end{algorithmic}
\end{algorithm}

\clearpage
\suppnote{Comparison with generative models for catalysis}
\label{note:catflow}

When comparing GACE to existing generative models for adsorbate--catalyst pairs, we computed validity using our atomic-radius-aware criterion ($d_{ij} > 0.75(r_i + r_j)$) and evaluated uniqueness with both \texttt{pymatgen}'s structure matching algorithm and our modified surface matching methodology. All surfaces (unrelaxed) were compared at the same vacuum length (20~\AA). CatFlow, a model conditioned on the adsorbate but not on the binding energy, provided roughly 24.5~k structures generated from the adsorbates in the ID validation set, which we used for this analysis. For CatDiT-AB \cite{doo_catalyst_2026}, a recent latent diffusion model conditioned on both adsorbate identity and binding energy, we used the released checkpoint and default sampling settings to generate one structure for each of the adsorbate--binding energy pairs in the ID validation set. GACE was conditioned on the same pairs, with bulk cell sizes sampled from the empirical cell size distribution. 

GACE achieves higher validity and compositional uniqueness than CatFlow, despite the additional energy conditioning and a 60\% reduction in model size (170~M vs.\ 430~M parameters). CatFlow achieves a validity of 52.88\%, whereas GACE achieves 58.68 $\pm$ 0.22\%. When the generated samples of both models are re-evaluated with the conventional interatomic distance check ($d_{ij} > 0.50$~\AA), GACE's validity rises to 96.21 $\pm$ 0.13\%, similar to the 97.36\% reported for CatFlow. This indicates that approximately 40\% of GACE structures and 46\% of CatFlow structures that pass the conventional check therefore contain interatomic distances shorter than $0.75(r_i + r_j)$, which we consider unphysical. Lastly, while CatFlow achieves slightly higher structural uniqueness (by roughly 2 percentage points under both matchers), GACE increases compositional uniqueness by 11.6 percentage points (52.14\% vs.\ 40.59\%).

CatDiT-AB matches GACE in validity (58.56\% vs.\ 58.68\%) and compositional uniqueness (52.09\% vs.\ 52.14\%) with higher structural uniqueness, attributed to its all-atom generation approach. However, it contains an additional 315~M parameters, and it often fails to generate the conditioned adsorbate. Roughly 42\% of generated structures contain an adsorbate whose element types or atom counts differ from the target. This is consistent with the 54.9\% mean adsorbate fidelity reported in their work \cite{doo_catalyst_2026}. GACE, like CatFlow, does not have this issue because it builds the adsorbate from the predefined atom types of the target. Lastly, GACE is almost 2$\times$ as fast in its generation speed. 

\renewcommand{\arraystretch}{1.2}
\begin{table}[h]
  \centering
  \caption{Comparison of GACE with CatFlow and CatDiT-AB. GACE values are the mean $\pm$ s.d.\ across three model seeds. CatFlow metrics are computed on the 24.5~k structures generated by its authors for the ID adsorbates. CatDiT-AB is a single run conditioned on the same ID validation adsorbates and binding energies as GACE. Sampling speeds for CatDiT-AB and GACE were measured on a single GH200 GPU with a batch size of 1000.}
  \label{tbl:catflow}
  \begin{tabular}{@{}lccc@{}}
    \toprule
    & CatFlow \cite{kim_catflow_2026} & CatDiT-AB \cite{doo_catalyst_2026} & GACE \\
    \midrule
    Parameters  & 430~M & 485~M & 170~M \\
    Validity, $d_{ij} > 0.75(r_i + r_j)$  & 52.88 \% & 58.56 \% & \textbf{58.68 $\pm$ 0.22 \%} \\
    Validity, $d_{ij} > 0.50$~\AA{} & \textbf{97.36} \% & 95.83 \% & 96.21 $\pm$ 0.13 \% \\
    Uniqueness, \texttt{StructureMatcher()} & 91.16 \% & \textbf{96.82} \% & 89.15 $\pm$ 0.04 \% \\
    Uniqueness, \texttt{SurfaceMatcher()} & 93.25 \% & \textbf{97.21} \% & 91.37 $\pm$ 0.07 \% \\
    Composition uniqueness & 40.59 \% & 52.09 \% & \textbf{52.14 $\pm$ 0.13} \% \\
    Adsorbate conditioning & 100 \% & 57.84 \% & \textbf{100} \% \\
    Sampling speed (structures / min) & *  & 333.33  & 597.61  \\
    Binding energy conditioning & No & Yes & Yes \\
    \bottomrule
  \end{tabular}

  \vspace{2pt}
  \begin{minipage}{\linewidth}
    \footnotesize * No CatFlow checkpoint was publicly available, so its sampling speed could not be measured.
  \end{minipage}
\end{table}

\clearpage
\suppnote{Model performance across ID and OOD adsorbates}

\textbf{Validity and uniqueness across all adsorbates}. The computed validity and uniqueness metrics across different cell sizes are shown in Supplementary Table \ref{tbl:id_ood_validity_uniqueness}. As shown, the structural uniqueness drops significantly at smaller bulk cell sizes. However, when the uniqueness is computed only among catalysts that share the same adsorbate, GACE's uniqueness exceeds 90\% for all nine adsorbates (Supplementary Table~\ref{tbl:per_ads}). However, the decreased sample size when examining per-adsorbate uniqueness contributes to the increased sample diversity. As shown in Supplementary Figure \ref{fig:uniq_v_n}, the uniqueness monotonically decreases with the sample count, dropping below 70\% for counts greater than 5,000 and bulk cell sizes of 4 atoms.

\begin{table}[!h]
\centering
\fontsize{10}{13}\selectfont
\setlength{\tabcolsep}{3pt}
\caption{Validity and surface uniqueness of GACE samples for ID and OOD adsorbates, by number of atoms in the bulk cell, $N_\text{bulk}$. Values are the mean $\pm$ standard deviation over three sampling seeds (0, 7, 42).}
\label{tbl:id_ood_validity_uniqueness}
\begin{tabular}{@{}lcccccc@{}}
\toprule
 & \multicolumn{2}{c}{Validity (\%)} & \multicolumn{4}{c}{Surface uniqueness (\%)} \\
\cmidrule(lr){2-3} \cmidrule(l){4-7}
 & & & \multicolumn{2}{c}{StructureMatcher} & \multicolumn{2}{c}{SurfaceMatcher} \\
\cmidrule(lr){4-5} \cmidrule(l){6-7}
$N_\text{bulk}$ & ID & OOD & ID & OOD & ID & OOD \\
\midrule
4  & 94.86 $\pm$ 0.02 & 93.89 $\pm$ 0.22 & 42.64 $\pm$ 0.19 & 43.27 $\pm$ 0.13 & 48.87 $\pm$ 0.09 & 49.40 $\pm$ 0.19 \\
8  & 84.90 $\pm$ 0.08 & 83.30 $\pm$ 0.08 & 60.32 $\pm$ 0.37 & 60.84 $\pm$ 0.15 & 64.35 $\pm$ 0.30 & 64.85 $\pm$ 0.10 \\
12 & 65.71 $\pm$ 0.16 & 64.70 $\pm$ 0.25 & 79.57 $\pm$ 0.13 & 79.39 $\pm$ 0.16 & 82.61 $\pm$ 0.10 & 82.42 $\pm$ 0.21 \\
All & 58.68 $\pm$ 0.22 & 57.65 $\pm$ 0.32 & 89.15 $\pm$ 0.04 & 89.31 $\pm$ 0.02 & 91.37 $\pm$ 0.07 & 91.53 $\pm$ 0.05 \\
\bottomrule
\end{tabular}
\end{table}

\begin{table}[!h]
  \centering
  \caption {Per-adsorbate uniqueness values computed among valid catalysts generated for the same adsorbate.}
  \label{tbl:per_ads}
  \begin{tabular}{@{}llc@{}}
    \toprule
    Split & Adsorbate & Uniqueness (\%) \\
    \midrule
    \multirow{6}{*}{ID}
      & O* & 93.75 \\
      & CH$_2$O* & 95.23 \\
      & C$_2$H(OH)$_2$* & 95.56 \\
      & C$_2$H$_4$OH* & 97.10 \\
      & NO$_2$* & 96.06 \\
      & NO$_3$* & 97.41 \\
    \midrule
    \multirow{3}{*}{OOD}
      & COCH$_2$OH* & 95.79 \\
      & NH$_2$* & 96.84 \\
      & HNO$_2$* & 95.53 \\
    \bottomrule
  \end{tabular}
\end{table}

\begin{figure}
    \centering
    \includegraphics[width=0.75\linewidth]{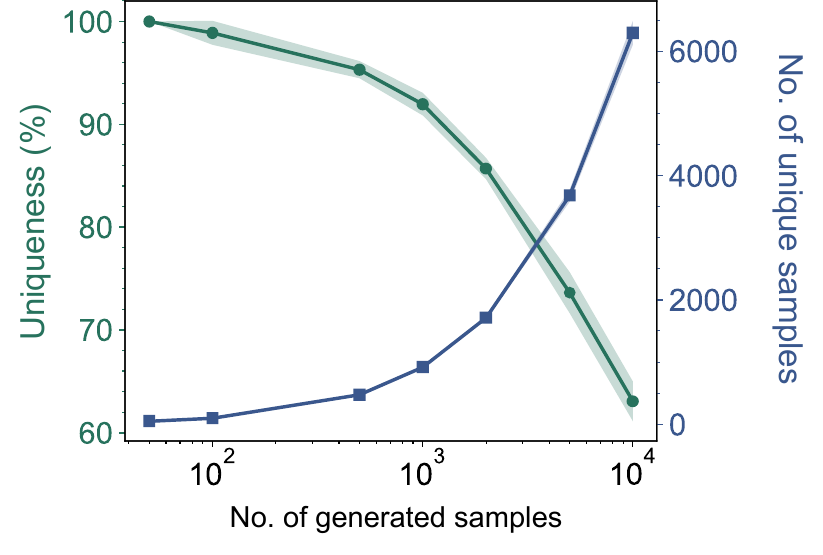}
    \caption{Structural uniqueness (left) and number of unique surfaces (right) versus number of generated samples, for 10,000 structures generated per adsorbate with four bulk cell atoms. Lines show the mean over nine adsorbates (six ID, three OOD) and shaded regions $\pm1$ standard deviation.}
    \label{fig:uniq_v_n}
\end{figure}

\begin{figure}[!h]
  \centering
  \includegraphics[width=1\linewidth]{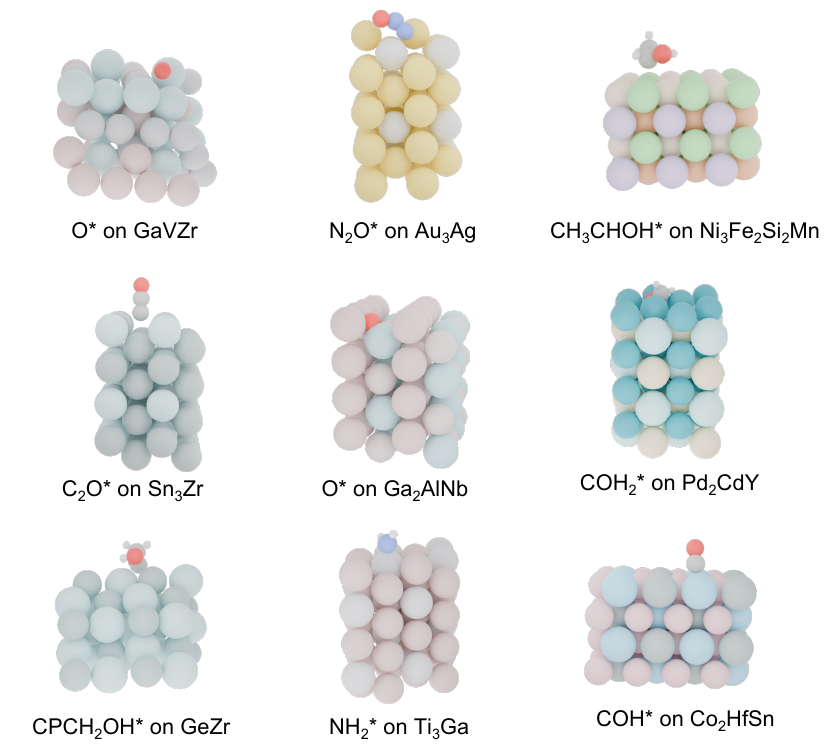}
  \caption{Representative unrelaxed GACE-generated structures for ID and OOD adsorbates across all bulk cell sizes.} 
  \label{fig:more_strucs}
\end{figure}

\clearpage
\medskip
\noindent \textbf{Sample generated catalysts.} Supplementary Figure \ref{fig:more_strucs} demonstrates additional generated catalysts for various adsorbates across different cell sizes. Structures contain elements that are common in OC20 but less common in practical catalysis, such as Hf, Zr, and Ga.

\clearpage
\suppnote{Structure relaxation and comparison to OC20} 

\noindent \textbf{Relaxation convergence.} Overall, the relaxation convergence and the average relaxation steps of the generated structures decrease slightly with the increased atom count in the bulk cell, as shown in Supplementary Table \ref{tbl:uma_relax}. We relaxed all generated structures for the ID and OOD adsorbates at every bulk cell size using the Universal Model for Atoms \cite{wood_uma_2025}. A structure is considered relaxed if the optimization converges below a force threshold of 0.05 eV/\AA{} within 200 optimization steps and the binding energy is at most 10 eV, which excludes highly unstable configurations. Because UMA computes the binding energy as the difference between the energies of the adsorbate--surface system and the bare surface, both relaxations must converge. 

\begin{table}[!h]
  \centering
  \caption{UMA relaxations of GACE structures across bulk cell sizes, where the values are averaged over ID and OOD adsorbates. Relaxed (\%) is computed over all generated structures, not only valid ones.}
  \label{tbl:uma_relax}
  \begin{tabular}{@{}lccc@{}}
    \toprule
    & & \multicolumn{2}{c}{Mean relaxation steps} \\
    \cmidrule(l){3-4}
    $N_\text{bulk}$ & Relaxed (\%) & Adsorbate + surface & Surface \\
    \midrule
    4   & 93.6 & 85.5  & 15.4 \\
    8   & 89.3 & 97.7  & 31.1 \\
    12  & 86.3 & 108.0 & 46.9 \\
    $h_\text{OC20}(N_\text{bulk})$ & 80.8 & 115.6 & 57.0 \\
    \bottomrule
  \end{tabular}
\end{table}

\clearpage
\noindent \textbf{OC20 vs GACE binding energies.} The distributional agreement between OC20 and GACE-generated structures maintains broadly across all cell sizes. However, $N_\text{bulk}=4$ structures show the strongest agreement, specifically when analyzing the Wasserstein distances between GACE and OC20. 4-atom bulk cells have an average Wasserstein distance of 0.21~eV across all adsorbates, while other bulk cell sizes have distances of 0.31~eV roughly. 

\begin{table}[h]
\centering
\small
\caption{Distribution match between UMA binding energies of valid GACE-generated structures and OC20 binding energies, by number of bulk cell atoms.}
\label{tbl:dist_match}
\begin{tabular}{l c cccc cccc}
\toprule
 & OC20 Val & \multicolumn{4}{c}{GACE mean (eV)} & \multicolumn{4}{c}{Wasserstein distance (eV)} \\
\cmidrule(lr){3-6} \cmidrule(lr){7-10}
Adsorbate & mean (eV) & 4 & 8 & 12 & $h_\text{OC20}(N_\text{bulk})$ & 4 & 8 & 12 & $h_\text{OC20}(N_\text{bulk})$ \\
\midrule
O & $-0.08 \pm 1.69$ & $-0.23$ & $-0.31$ & $-0.08$ & $-0.38$ & $0.17$ & $0.25$ & $0.11$ & $0.31$ \\
CH$_2$O & $-1.59 \pm 1.26$ & $-1.70$ & $-1.66$ & $-1.50$ & $-1.79$ & $0.18$ & $0.14$ & $0.21$ & $0.25$ \\
COCH$_2$OH & $-2.77 \pm 1.61$ & $-2.74$ & $-2.73$ & $-2.69$ & $-2.71$ & $0.16$ & $0.18$ & $0.17$ & $0.18$ \\
C$_2$H(OH)$_2$ & $-1.86 \pm 1.56$ & $-2.01$ & $-2.04$ & $-1.86$ & $-2.06$ & $0.17$ & $0.25$ & $0.17$ & $0.31$ \\
C$_2$H$_4$OH & $-3.55 \pm 1.01$ & $-3.55$ & $-3.63$ & $-3.64$ & $-3.52$ & $0.12$ & $0.12$ & $0.28$ & $0.17$ \\
NH$_2$ & $-0.98 \pm 1.13$ & $-1.24$ & $-1.18$ & $-1.05$ & $-1.19$ & $0.27$ & $0.21$ & $0.17$ & $0.26$ \\
NO$_2$ & $1.58 \pm 2.61$ & $1.39$ & $1.03$ & $1.28$ & $1.05$ & $0.31$ & $0.57$ & $0.59$ & $0.55$ \\
NO$_3$ & $1.60 \pm 3.75$ & $1.60$ & $1.15$ & $0.98$ & $1.30$ & $0.31$ & $0.49$ & $0.63$ & $0.49$ \\
HNO$_2$ & $1.67 \pm 3.04$ & $1.56$ & $1.11$ & $1.47$ & $1.84$ & $0.25$ & $0.61$ & $0.31$ & $0.25$ \\
\midrule
\textbf{Mean} & $\mathbf{-0.67}$ & $\mathbf{-0.77}$ & $\mathbf{-0.92}$ & $\mathbf{-0.79}$ & $\mathbf{-0.83}$ & $\mathbf{0.21}$ & $\mathbf{0.31}$ & $\mathbf{0.30}$ & $\mathbf{0.31}$ \\
\bottomrule
\end{tabular}
\end{table}

\clearpage
\suppnote{Binding energy conditioning} 
Overall, GACE's conditioning adherence is consistent with the broader trend among conditional generative models, which generally struggle to propose candidates that adhere closely to their target property \cite{jin_molguidance_2025, zeng_propmolflow_2026}.  Supplementary Table \ref{tbl:cond_adherence} shows mean absolute errors (MAEs) around 1.32~eV and median errors of 0.95~eV when comparing the MLIP-computed binding energy to the targeted value. If we consider the percentage of structures within a threshold, roughly 7.2\% of generated structures are within 0.10~eV of their target binding energy, while 19.7\% fall within 0.30~eV. 4-atom bulk cells show marginally better conditioning adherence, due to their validity.

\begin{table}[!h]
  \centering
  \small
  \caption{Conditioning adherence of valid GACE structures by number of bulk cell atoms, measured as the absolute difference between the UMA and target binding energies of converged structures with $E_\text{bind} \leq 10$~eV. Values are the mean and standard deviation over adsorbates.}
  \label{tbl:cond_adherence}
  \begin{tabular}{@{}lccccc@{}}
    \toprule
    & & & \multicolumn{3}{c}{Within (\%)} \\
    \cmidrule(l){4-6}
    $N_\text{bulk}$ & MAE (eV) & Median (eV) & 0.10 eV & 0.20 eV & 0.30 eV \\
    \midrule
    4   & $1.23 \pm 0.52$ & $0.87 \pm 0.32$ & $7.1 \pm 3.6$ & $14.7 \pm 5.3$ & $21.6 \pm 5.8$ \\
    8   & $1.33 \pm 0.48$ & $0.98 \pm 0.29$ & $7.0 \pm 2.3$ & $13.4 \pm 3.0$ & $19.6 \pm 4.1$ \\
    12  & $1.35 \pm 0.42$ & $0.98 \pm 0.30$ & $7.1 \pm 2.1$ & $12.5 \pm 3.6$ & $17.9 \pm 5.6$ \\
    $h_\text{OC20}(N_\text{bulk})$ & $1.34 \pm 0.47$ & $0.95 \pm 0.35$ & $7.4 \pm 2.2$ & $13.1 \pm 3.3$ & $19.8 \pm 4.1$ \\
    \bottomrule
  \end{tabular}
\end{table}

\begin{figure}[!t]
    \centering
    \includegraphics[width=1\linewidth]{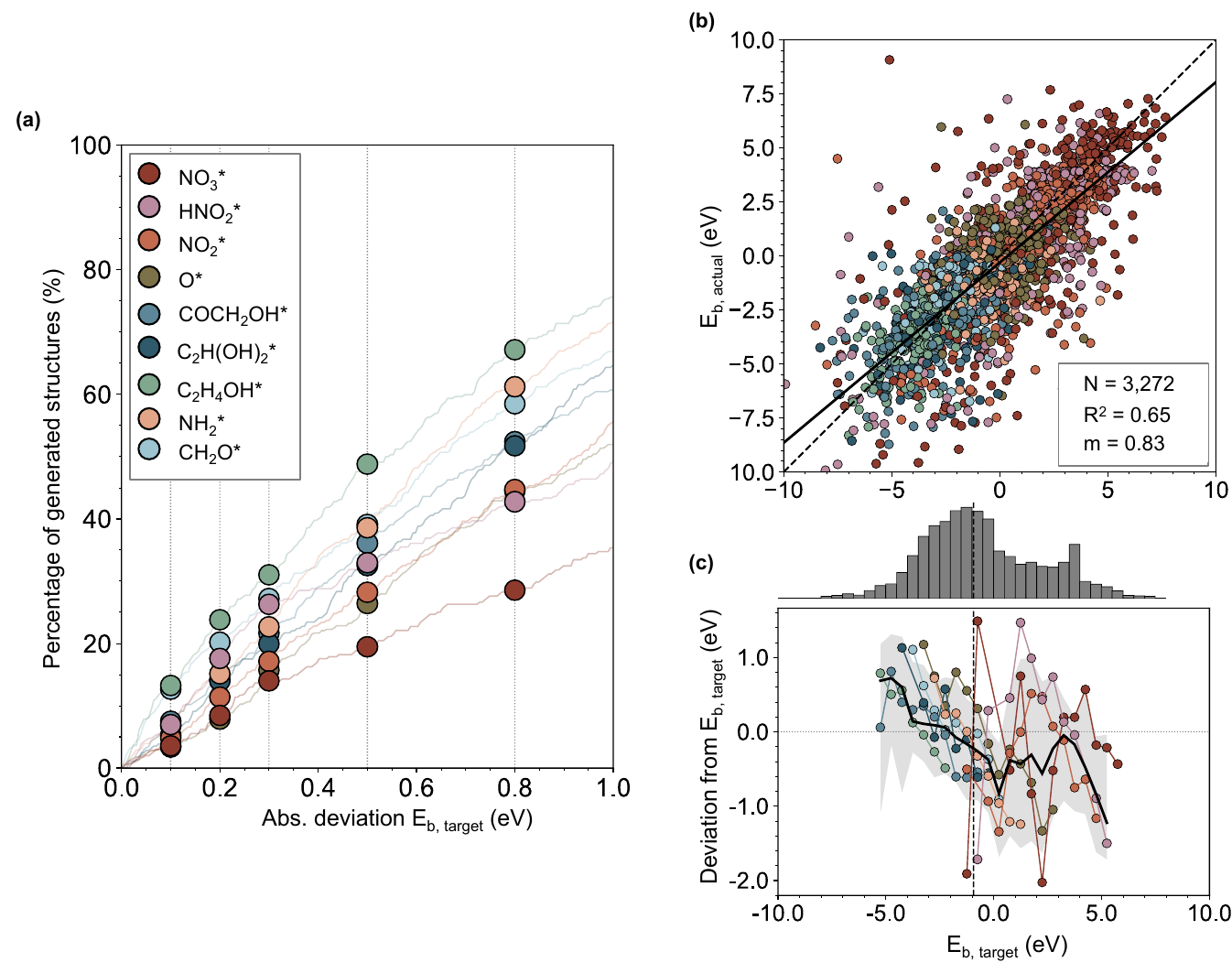}
    \caption{\textbf{(a)} Cumulative percentage of generated structures whose actual binding energy lies within a given absolute deviation of the target $E_\text{bind}^\text{target}$. Markers show the percentage at 0.1, 0.2, 0.3, 0.5, and 0.8~eV (dotted lines). \textbf{(b)} Actual binding energy $E_\text{bind}^\text{actual}$ against the target $E_\text{bind}^\text{target}$ for all generated structures, colored by adsorbate. The dashed line is parity and the solid line is a linear fit. \textbf{(c)} Deviation from the target ($E_\text{bind}^\text{actual} - E_\text{bind}^\text{target}$) binned by $E_\text{bind}^\text{target}$. Colored markers are per-adsorbate bin medians, where the solid black line is the median over all adsorbates, and the shaded band shows the spread across structures. The median binding energy is indicated by the vertical dashed line.}
    \label{fig:e_cond}
\end{figure}

Supplementary Figure \ref{fig:e_cond}a shows the percentage of generated samples falling within a given threshold of the target binding energy for 4-atom bulk cells, across all nine adsorbates. On average, only 7.13\% $\pm$ 3.40\% of the generated samples fall within 0.10 eV of their target, and this percentage grows sublinearly as the threshold widens, only reaching approximately 50\% at 0.80 eV. O*, NO$_3$*, and NO$_2$* have the lowest overall percentages, while C$_2$H$_4$OH* and CH$_2$O* maintain the highest overall percentages, albeit still relatively small. Despite the disparity between the target and computed binding energies, the conditioning value systematically shifts the binding energies of the generated samples. As shown in Supplementary Figure~\ref{fig:e_cond}b, the computed binding energy increases with the target value, with a slope of 0.84 and an $R^2$ of 0.65. This indicates that GACE does not ignore the conditioning label. Instead, the wide spread around the line of best fit (black) is consistent with the difficulty of learning the inverse mapping from binding energy to structure. Furthermore, the slope below unity indicates that generated binding energies are pulled toward the training-set median. Because of this, the deviation grows as the target energy moves away from the median value, where training data are sparse. This finding is supported by Supplementary Figure \ref{fig:e_cond}c, which shows a systematic trend in the deviation from the target binding energy with the distance from the median value in the dataset. 

Overall, we explored additional techniques to improve conditioning performance, including classifier-free guidance (CFG) \cite{ho_classifier-free_2022} and adaptive layer normalization (AdaLN) \cite{peebles_scalable_2023}, without noticeable improvements. Therefore, we conclude that any substantial improvement would most likely come with more involved algorithmic implementations, including reinforcement learning-based strategies, which we leave as follow-up work. 

\clearpage
\suppnote{Generation pipeline for O*, NH$_2$*, and NO$_2$*}

\textbf{Validity, uniqueness, and novelty.} The breakdown of the generative pipeline pass rates for each adsorbate and binding energy is shown in Supplementary Table \ref{tbl:per_ads_metrics}, along with the post-hoc uniqueness and novelty calculations for the surfaces. We define surface novelty as the percentage of catalysts whose surface (adsorbate removed) does not match any OC20 surface paired with the same adsorbate across all training and validation sets. Surface and composition in OC20 train are the percentages whose surface or composition matches at least one of the 213,681 unique OC20 training surfaces. Composition matches must lie within a fractional-composition tolerance of 0.05 of at least one OC20 training surface.

\begin{table}[!h]
\centering
\footnotesize
\setlength{\tabcolsep}{3pt}
\renewcommand{\arraystretch}{0.95}
\caption{Per-adsorbate performance of the GACE generation pipeline for 10,000 samples per target binding energy. Structural validity, structural uniqueness and relaxation rate are sequential stages of the pipeline, each given as a percentage of the structures that passed the previous stage. Mean rows give mean $\pm$ standard deviation over the three targets.}
\label{tbl:per_ads_metrics}
\resizebox{\textwidth}{!}{%
\begin{tabular}{@{}lcccccccc@{}}
\toprule
 & \multicolumn{4}{c}{Pipeline stages (\%)} & \multicolumn{4}{c}{Post-hoc on all structures w/in 0.30 eV of target (\%)} \\
\cmidrule(lr){2-5} \cmidrule(l){6-9}
\begin{tabular}[c]{@{}c@{}}Target\\$E_\text{bind}$ (eV)\end{tabular} & \begin{tabular}[c]{@{}c@{}}Structural\\validity\end{tabular} & \begin{tabular}[c]{@{}c@{}}Structural\\uniqueness\end{tabular} & \begin{tabular}[c]{@{}c@{}}Relaxation\\rate\end{tabular} & \begin{tabular}[c]{@{}c@{}}Overall pass\\rate\end{tabular} & \begin{tabular}[c]{@{}c@{}}Surface\\uniqueness\end{tabular} & \begin{tabular}[c]{@{}c@{}}Surface novelty \\ per ads.\end{tabular} & \begin{tabular}[c]{@{}c@{}}Surface in\\OC20 train\end{tabular} & \begin{tabular}[c]{@{}c@{}}Composition in\\OC20 train\end{tabular} \\
\midrule
\multicolumn{9}{@{}l}{\textbf{NH$_2^*$}} \\
$-$2.09 & 94.30 & 85.91 & 97.91 & 79.32 & 72.76 & 94.63 & 75.9 & 87.9 \\
$-$0.97 & 95.70 & 85.07 & 97.74 & 79.57 & 75.16 & 93.09 & 77.5 & 89.2 \\
$-$0.15 & 96.31 & 84.61 & 97.07 & 79.10 & 76.67 & 94.27 & 73.3 & 88.9 \\
\textbf{Mean} & \textbf{95.44 $\pm$ 0.84} & \textbf{85.20 $\pm$ 0.54} & \textbf{97.57 $\pm$ 0.36} & \textbf{79.33 $\pm$ 0.19} & \textbf{74.86 $\pm$ 1.61} & \textbf{94.00 $\pm$ 0.66} & \textbf{75.5 $\pm$ 1.7} & \textbf{88.7 $\pm$ 0.5} \\
\midrule
\multicolumn{9}{@{}l}{\textbf{NO$_2^*$}} \\
$-$0.76 & 93.35 & 95.18 & 93.96 & 83.48 & 78.10 & 89.70 & 77.9 & 88.9 \\
1.69 & 95.76 & 88.79 & 95.09 & 80.85 & 81.86 & 86.45 & 80.8 & 89.2 \\
4.14 & 96.63 & 82.22 & 94.80 & 75.32 & 70.63 & 87.09 & 71.7 & 89.5 \\
\textbf{Mean} & \textbf{95.25 $\pm$ 1.39} & \textbf{88.73 $\pm$ 5.29} & \textbf{94.62 $\pm$ 0.48} & \textbf{79.88 $\pm$ 3.40} & \textbf{76.86 $\pm$ 4.67} & \textbf{87.75 $\pm$ 1.41} & \textbf{76.8 $\pm$ 3.8} & \textbf{89.2 $\pm$ 0.2} \\
\midrule
\multicolumn{9}{@{}l}{\textbf{O$^*$}} \\
$-$1.76 & 92.70 & 77.10 & 95.87 & 68.52 & 85.56 & 86.05 & 70.8 & 82.6 \\
$-$0.07 & 95.23 & 77.33 & 96.33 & 70.94 & 80.96 & 82.76 & 73.6 & 87.7 \\
1.62 & 95.44 & 77.57 & 94.19 & 69.73 & 76.05 & 85.29 & 68.3 & 88.8 \\
\textbf{Mean} & \textbf{94.46 $\pm$ 1.25} & \textbf{77.33 $\pm$ 0.19} & \textbf{95.46 $\pm$ 0.92} & \textbf{69.73 $\pm$ 0.99} & \textbf{80.86 $\pm$ 3.88} & \textbf{84.70 $\pm$ 1.41} & \textbf{70.9 $\pm$ 2.2} & \textbf{86.4 $\pm$ 2.7} \\
\bottomrule
\end{tabular}%
}
\end{table}

 \medskip
\noindent \textbf{Change in elemental distributions.} For the 30k samples generated for NH$_2$*, NO$_2$*, and O* across three binding energies each, the target binding energy shifts the elemental composition of the generated catalysts. For all three adsorbates shown in Supplementary Figure \ref{fig:dumbbell}, more negative targets increase the fraction of catalysts containing non-noble elements such as Ti, Hf, and Zr, while more positive targets increase the fraction containing noble elements such as Pd, Pt, and Ag.

\begin{figure}[h]
  \centering
  \includegraphics[width=1\linewidth]{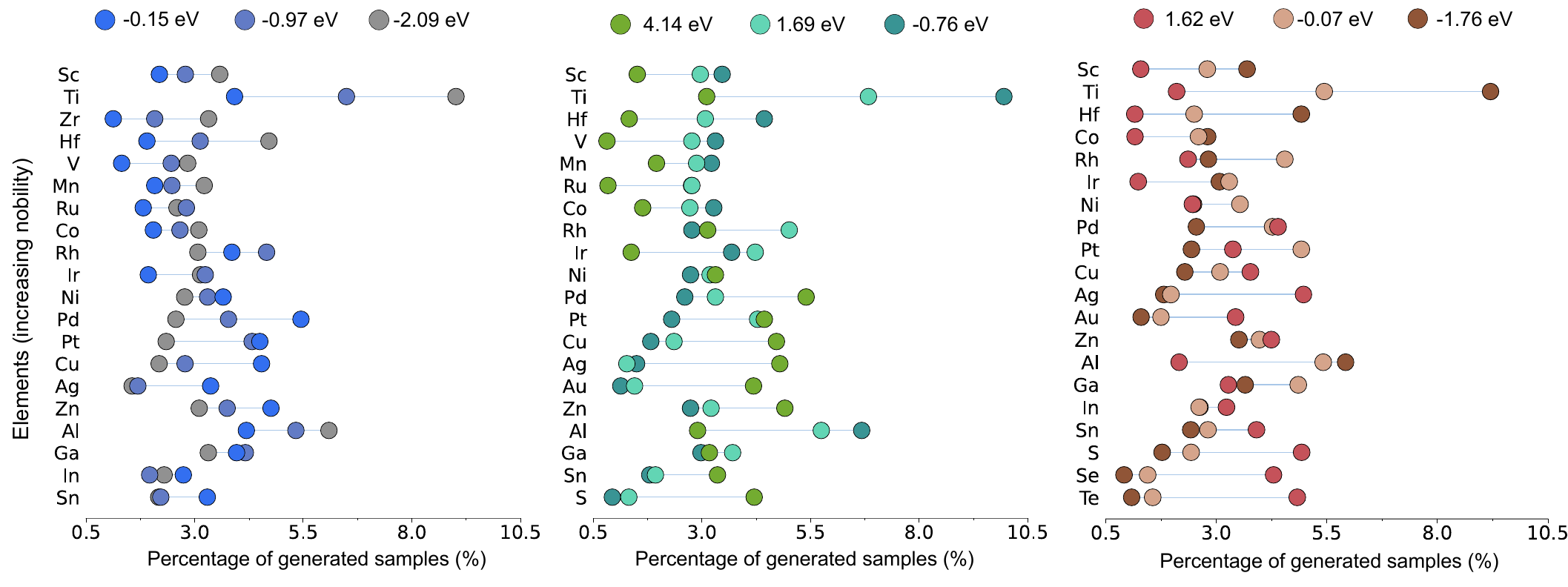}
  \caption{Percentage of generated catalysts containing each element for (\textbf{a}) NH$_2$*, (\textbf{b}) NO$_2$*, and (\textbf{c}) O*. Each row shows the three targets as markers joined by a line spanning their range.}
  \label{fig:dumbbell}
\end{figure}

\clearpage
\suppnote{Inverse design for nitrate reduction}

\begin{figure}[h]
    \centering
    \includegraphics[width=0.65\linewidth]{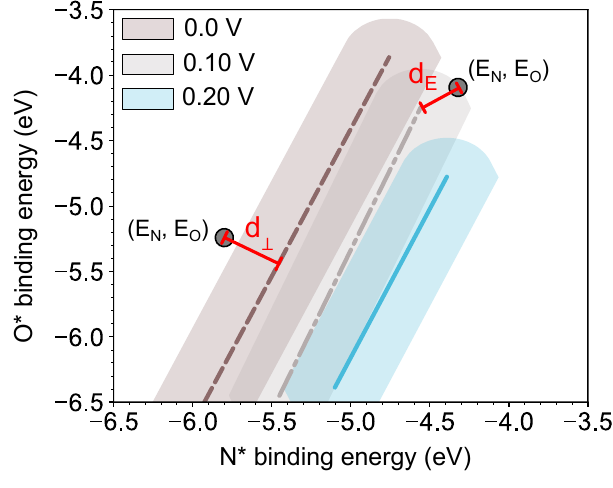}
    \caption{Activity screening criterion for ENR catalysts, where the lines show the high-activity trends in N$^*$ and O$^*$ binding energy space at 0.0, 0.10, and 0.20~V vs.\ RHE, and the shaded regions mark a distance of 0.30~eV from each line.}
    \label{fig:volc_plot}
\end{figure}

\textbf{Projecting the activity maps onto a single plot.} We identified high-activity regions from previously developed volcano activity plots for nitrate reduction \cite{liu_activity_2019, wang_increasing_2021}. Following Tran et al.\ \cite{tran_screening_2022}, Supplementary Figure~\ref{fig:volc_plot} projects the regions of high activity at 0.0, 0.10, and 0.20~V vs.\ RHE onto a single plot of the computed N and O binding energies, which lie within the target window $E_\text{N} \in [-6.5,\,-3.6]$~eV and $E_\text{O} \in [-6.3,\,-4.0]$~eV. Catalysts within 0.30~eV of a line, shown by the shaded regions, are expected to be active for nitrate reduction at that potential.

For each catalyst with binding energies $(E_{\text{O}}, E_{\text{N}})$, we computed its distance $d_i$ to each activity segment $i$ with endpoints $\bm{p}^i_1 = (E^i_{\text{O},1}, E^i_{\text{N},1})$ and $\bm{p}^i_2 = (E^i_{\text{O},2}, E^i_{\text{N},2})$, where $E^i_{\text{N},1} < E^i_{\text{N},2}$. Following eq.~(\ref{eq:dist_calc}), when the catalyst lies within the domain of segment $i$ (i.e., $E^i_{\text{N},1} \le E_{\text{N}} \le E^i_{\text{N},2}$), $d_i$ is the perpendicular distance to the line through the segment, with slope $m_i$ and intercept $b_i$. Otherwise, $d_i$ is the Euclidean distance to the nearer endpoint. A catalyst was marked as active at every potential for which $d_i \le 0.30$~eV.

\begin{equation}
d_i =
\begin{cases}
\lVert (E_{\text{O}},E_{\text{N}}) - \bm{p}^i_2 \rVert, & E_{\text{N}} > E^i_{\text{N},2}\\[2pt]
\lVert (E_{\text{O}},E_{\text{N}}) - \bm{p}^i_1 \rVert, & E_{\text{N}} < E^i_{\text{N},1}\\[2pt]
\dfrac{\lvert m_i E_{\text{O}} - E_{\text{N}} + b_i \rvert}{\sqrt{1+m_i^2}}, & \text{otherwise}
\end{cases}
\label{eq:dist_calc}
\end{equation}

\medskip
\noindent \textbf{Re-scaling PBE binding energies.} We rescaled the N- and O-computed binding energies used for existing ENR volcano plots \cite{wang_increasing_2021, liu_activity_2019} to match the OC20 functional (revised Perdew--Burke--Ernzerhof (RPBE)), as well as the adsorbate reference energy. We randomly sampled N-bound and O-bound structures from OC20 and recomputed their binding energy with the PBE functional, referenced to the DFT-computed atomic energies of N and O. Shown in Supplementary Figure~\ref{fig:pbe_rpbe}, the line of best fit with the slope fixed gives constant offsets of $\Delta_{\text{N}} = 5.411$~eV ($n=62$, $R^2=0.986$) and $\Delta_{\text{O}} = 5.898$~eV ($n=67$, $R^2=0.933$). Therefore, the optimal activity binding energies from the PBE functional are rescaled to represent OC20-referenced binding energies according to $E^{\text{GACE}}_{\text{X}} = E^{\text{PBE}}_{\text{X}} + \Delta_{\text{X}}$, where $E^{\text{GACE}}_{\text{X}}$ represents the properly referenced conditioning label for GACE, and  $E^{\text{PBE}}_{\text{X}}$ represents the PBE-computed binding energy from activity analyses. 

\begin{figure}[h]
    \centering
    \includegraphics[width=\linewidth]{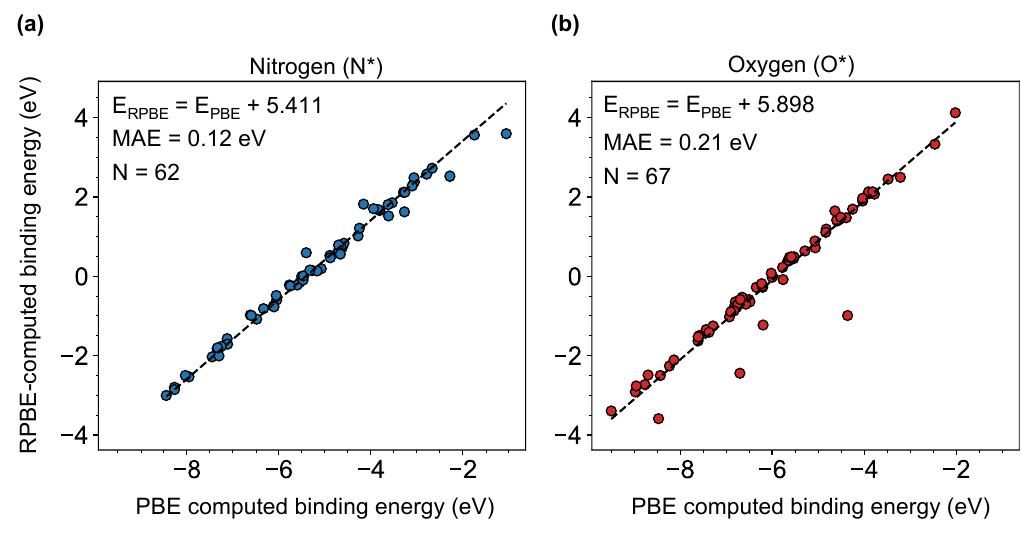}
    \caption{OC20 (RPBE) versus PBE binding energies for \textbf{(a)} N$^*$ and \textbf{(b)} O$^*$.  The dashed lines indicate the lines of best fit.}
    \label{fig:pbe_rpbe}
\end{figure}

\medskip
\noindent \textbf{Biasing generation toward ENR-relevant materials.} Compositional inpainting fixes one bulk cell atom to an element drawn uniformly from $\mathcal{E} = \{$Ru, Rh, Cu, Pd, Pt, Ni, Co, Fe$\}$ with probability $p_\text{unmask} = 0.50$. Supplementary Table~\ref{tbl:inpaint} compares inpainted and unbiased generation for the matched N- and O-bound set.

\begin{table}[h]
  \centering
  \caption{Unbiased versus inpainted generation for nitrate reduction.}
  \label{tbl:inpaint}
  \begin{tabular}{@{}lcc@{}}
    \toprule
    & Unbiased & Inpainted \\
    \midrule
    Contains $\geq 1$ target element (\%) & 63.1 & 86.1 \\
    Structural uniqueness (\%) & 58.1 & 54.1 \\
    Compositional uniqueness (\%) & 23.7 & 21.5 \\
    Matched catalysts & 1584 & 1685 (+101) \\
    Pipeline pass rate, N-bound (\%) & 45.2 & 44.0 \\
    Pipeline pass rate, O-bound (\%) & 41.5 & 39.6 \\
    \bottomrule
  \end{tabular}
  
\end{table}

\begin{figure}[!h]
    \centering
    \includegraphics[width=0.75\linewidth]{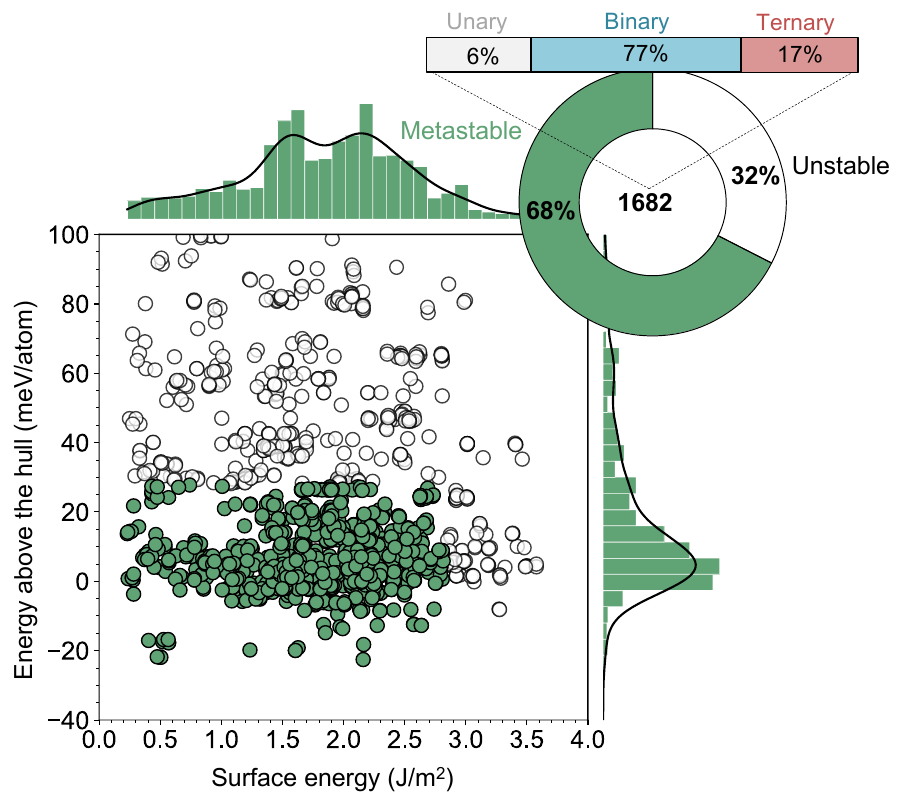}
    \caption{Energy above the convex hull versus surface energy for 1,682 generated structures. Filled green markers denote metastable structures ($\Delta E_\text{hull} < 28$~meV/atom and $\gamma_s < 2.84$~J/m$^2$), and open markers denote unstable ones. The inset donut gives the metastable fraction, and the bar above it breaks the structures into unary, binary and ternary compositions.}
    \label{fig:enr_meta}
\end{figure}

\clearpage
\medskip 
\noindent \textbf{Metastability of matched catalysts.} Supplementary Figure \ref{fig:enr_meta} shows the computed energies above the hull and surface energies for the matched catalysts for ENR. 68\% of the 1,682 candidates for which metastability could be computed were classified as metastable, defined as having an energy above the convex hull $\Delta E_\text{hull} < 28$~meV/atom and a surface energy $\gamma_s < 2.84$~J/m$^2$ \cite{tolborg_free_2022}. 

\clearpage
\medskip
\noindent \textbf{DFT validation of N and O binding energies.} For randomly selected 40 N-bound and O-bound generated catalysts, we validated their MLIP-computed binding energies with DFT calculations, shown in Supplementary Figure \ref{fig:mlip_v_dft_enr}. 86\% to 90\% of the candidates were relaxed with DFT and show strong agreement with their MLIP-computed binding energies. Because these catalysts were matched for the ENR case study, we used the bare surface from the N-bound set as the reference surface energy for computing O binding energies. 

\begin{figure}[!h]
    \centering
    \includegraphics[width=1\linewidth]{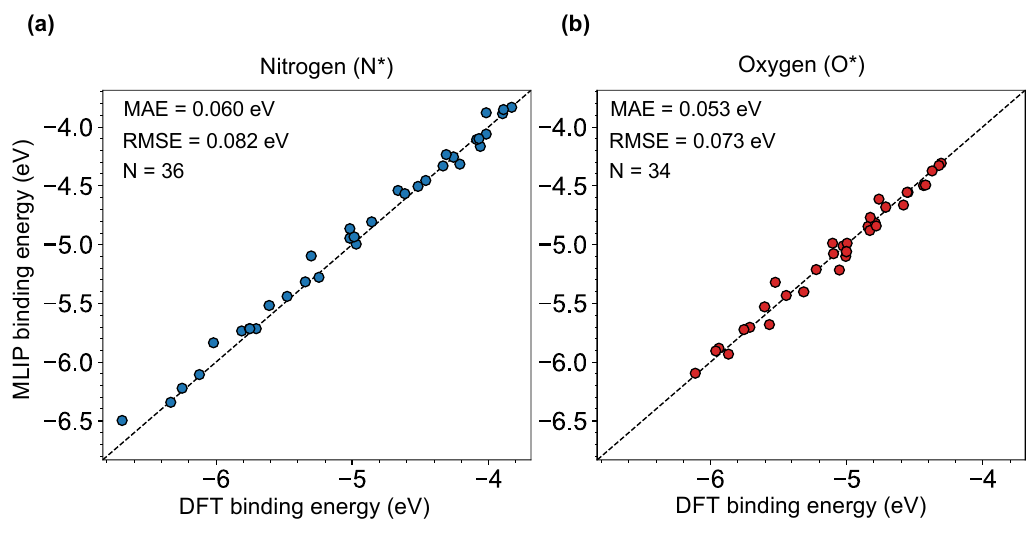}
    \caption{Parity of MLIP (UMA) and DFT binding energies for \textbf{(a)} N$^*$ and \textbf{(b)} O$^*$ on GACE-generated catalysts. Each inset shows mean absolute error (MAE), root-mean-square error (RMSE) and the number of systems ($N$).}
    \label{fig:mlip_v_dft_enr}
\end{figure}

\bibliographystyle{unsrtnat}
\bibliography{references}